\documentclass[a4paper,fleqn]{cas-sc}

\usepackage[numbers]{natbib}

\usepackage{amsmath, bm}
\usepackage{lineno}
\usepackage{url}
\usepackage{float}
\usepackage{subcaption}
\usepackage{algorithm}
\usepackage{algpseudocode}
\usepackage{longtable}
\usepackage{nomencl}

\makenomenclature
\usepackage{amsfonts}

\usepackage{xcolor, soul}
\sethlcolor{yellow}

\newcommand{\tenone}[1]{{\ensuremath{\boldsymbol{#1}}}}
\newcommand*{\tentwo}[1]{\tenone{\tenone{#1}}}

\newcommand*{\tenfour}[1]{\tentwo{\tentwo{#1}}}

\newcommand*{\x}{\tenone{x}}

\newcommand*{\strain}{\tentwo{\epsilon}}

\newcommand*{\Stress}{\langle \tentwo{\sigma} \rangle}
\newcommand*{\Strain}{\langle \tentwo{\epsilon} \rangle }

\newcommand*{\grad}[1]{\tenone{\nabla}({#1})}
\newcommand*{\green}{\tenfour{\mathcal{H}}}

\begin{document}
\let\WriteBookmarks\relax
\def\floatpagepagefraction{1}
\def\textpagefraction{.001}
\shorttitle{Geometrical, transport and mechanical tortuosities of digital porous rocks}
\shortauthors{A. Sac-Morane et~al.}

\title[mode = title]{Geometrical, transport and mechanical tortuosities of digital porous rocks: correlations and their limits}                      

\author[1]{A. Sac-Morane}[orcid=0009-0008-5454-8107]
\cormark[1]
\fnmark[1]
\ead{alexandre.sac-morane@enpc.fr}
\ead[url]{https://alexsacmorane.github.io/}
\credit{Conceptualization, Methodology, Software, Validation, Formal analysis, Investigation, Writing - Original Draft, Visualization}

\affiliation[1]{organization={Navier, CNRS, Université Gustave Eiffel, ENPC, Institut Polytechnique de Paris},
                city={Marne-la-Vallée},
                country={France}}
\cortext[cor1]{Corresponding author}
\fntext[fn1]{These authors contributed equally to this work}

\author[1]{M. Olarte-Garzon}[orcid=0000-0003-0253-5618]
\fnmark[1]
\credit{Methodology, Software, Validation, Investigation, Writing - Original Draft}
\ead{maria-camila.olarte-garzon@enpc.fr}

\author[1]{J.-M. Pereira}[orcid=0000-0002-0290-5191]
\ead{jean-michel.pereira@enpc.fr}
\ead[url]{https://navier-lab.fr/equipe/pereira-jean-michel/}
\credit{Conceptualization, Funding acquisition, Supervision, Writing – review \& editing}

\author[1]{P. Braun}[orcid=0000-0003-3207-5018]
\ead{philipp.braun@enpc.fr}
\ead[url]{https://navier-lab.fr/equipe/braun-philipp/}
\credit{Conceptualization, Funding acquisition, Supervision, Writing – review \& editing}

\begin{abstract}
Tortuosity is a key descriptor of transport in porous media, but its extension to mechanical and coupled hydro-thermo-mechanical properties remains insufficiently explored. This study introduces and evaluates physics-based tortuosity indices for transport, elastic, and thermo-mechanical properties of synthetic porous geomaterials. A database of two-phase microstructures is generated using several morphological algorithms and analysed within a digital rock physics framework. Geometrical tortuosities of the pore and solid phases are computed using a fast marching method, whereas effective permeability, thermal conductivity, elastic stiffness, and thermo-mechanical coupling coefficients are obtained from a greyscale FFT-based homogenization scheme.
The results show that pore and solid geometrical tortuosities are mutually constrained by the connectivity of the two phases. Within individual microstructure groups, geometrical tortuosity correlates with physical tortuosity, demonstrating that effective transport and mechanical properties are governed by the organization of the active phase. A strong linear correlation is found between thermal and stiffness-based physical tortuosities, indicating that thermal conductivity may serve as a proxy for mechanical stiffness in microstructurally similar porous rocks. This correlation weakens for highly tortuous solid networks, where local mechanical and thermal fields become increasingly misaligned. The proposed framework therefore provides both a microstructural interpretation of thermo-mechanical property correlations and a basis for assessing their range of validity in porous media characterization.
\end{abstract}


\maketitle





\section{Introduction}

Porous geomaterials are encountered in many natural and engineered systems. Their macroscopic properties are controlled by pore-scale and grain-scale organization.
This is relevant to georesources \cite{Chamine2023}, geothermal systems \cite{McCartney2016}, CO$_2$ storage \cite{Kanin2024,Liu2026}, hydrogen storage \cite{Heinemann2021, Lesueur2023}, radioactive waste disposal \cite{Ren2026}, and more generally porous-material design \cite{Wang2024}.

Considering the extreme in-situ conditions of underground geomaterials (depth, temperature, and pressure), the extraction of samples remains technically difficult and highly expensive.
The development of computing resources has opened avenues to the emergence of numerical laboratory approaches.
This framework, referred to as \emph{Digital Rock Physics}, is based on the explicit description of the microstructure and the intrinsic behavior of the elementary phases to estimate the constitutive laws of the sample \cite{Dvorkin2011,Andra2013}, such as elastic properties for porous rock \cite{Han2014, SacMorane:2026b}, alteration laws of these mechanical parameters due to chemical damage \cite{SacMorane:2026, SacMorane:2026c}, mechanical yield functions \cite{Guevel2022, Lesueur2022, Lindqwister2025, OlarteGarzon2026b}, or hydraulic permeability \cite{Lesueur2022b, Zwarts2027}.
Subsequently, the upscaling of the microscale behavior can inform the constitutive laws employed in models at a larger scale, such as a rock sample or an underground reservoir \cite{Lesueur2020, Wu2025, Sun2026}.

With this explicit description of the microstructure, researchers tried to correlate morphometers, scalars that translate the geometry, with the multiphysical properties at the sample scale.
In particular, Minkowski functionals emerge as relevant for predicting the mechanical \cite{Guevel2022, Lindqwister2025} and the hydraulic \cite{Zwarts2027, Slotte2020} behavior of the microstructure.  
In particular, these morphometers represent the porosity, the specific surface, the grain size, and the Euler characteristic \cite{Armstrong2019}.
However, their predictive ability is limited for structures exhibiting highly irregular geometries and the presence of microporosity \cite{Slotte2020}.
The fundamental assumption underlying this prediction is Hadwiger’s theorem \cite{Klain1995}, which is valid only for additive functionals (valuations).
Consequently, its applicability is restricted to properties that satisfy the valuation property.
However, many multiphysical properties of porous media are not additive as they depend strongly on the organization of the microstructure or preferential directions (anisotropy).

To overcome these limitations, tortuosity is investigated as a complementary morphometric descriptor that captures connectivity and spatial organization of the phases within the microstructure \cite{Ghanbarian2013, Holzer2023}. 
Geometrical tortuosity is commonly defined as the ratio between the length of a connected path through a given phase and the corresponding Euclidean distance.
In the present work, this quantity is evaluated from the voxelized microstructure by estimating effective path lengths within both the pore and solid phases.
Although this definition provides useful information on the morphology of the connected domains, it remains purely geometrical and is therefore not directly linked to the effective hydraulic, thermal, or mechanical response of a sample.
For this reason, physics-based definitions of tortuosity are also considered, in which tortuosity is inferred from the reduction of an effective property relative to the intrinsic property of the active phase and the porosity of the sample.
It is worth noting that this morphometer depends on the physics involved.
For instance, it has been shown in \cite{Zhu2026} that the hydraulic tortuosity is always larger than the electric tortuosity, even if the mechanisms occur in a common pore space. 
Hydraulic and electrical tortuosities may differ because hydraulic flow is strongly affected by pore constrictions and pore-throat sizes, whereas electrical conduction is less sensitive to local variations in pore size as long as the conducting phase remains connected. 
An advantage of physics-based tortuosity is that it can be associated with the domain involved in the considered mechanism. Hydraulic transport reflects the organization of the pore phase, while thermal conduction and mechanical load transfer considered in this work are mainly governed by the solid phase. These physical tortuosities can therefore be directly compared with the corresponding geometrical tortuosities of the active phase.

While geometrical and transport tortuosities are widely used to understand flow and diffusion in porous media, their relation to mechanical stiffness has received less attention.
Porosity-stiffness laws for porous ceramics have been formulated by analogy with conductivity models, with exponents attributed to the tortuosity of the solid \cite{wagh_open_1991,pabst_critical_2015}. More generally, cross-property relations link the effective conductivity and elastic moduli of porous
materials, either as rigorous bounds \cite{gibiansky_rigorous_1998} or as explicit
micromechanical correlations \cite{kachanov_explicit_2001}. However, these approaches rely either on idealized pore geometries or on a single class of microstructures, and they do not compare transport and mechanical tortuosities with the geometrical tortuosity of the phase that carries each process. It thus remains unclear under which microstructural conditions the paths of heat conduction and of mechanical load transfer coincide.

The present contribution addresses this question with a digital rock physics approach. A database of 330 microstructures, generated with 17 algorithms and including CT-scan-based samples, is characterized by geometrical tortuosities and by physics-based tortuosities derived from hydraulic, thermal and elastic effective properties. Three questions are examined: (i) whether geometrical and physics-based tortuosities are correlated, and at which scale (across or within microstructure groups); (ii) whether the thermal and mechanical
tortuosities are related, and how this relation compares with classical micromechanical estimates; and (iii) why this relation breaks down for strongly tortuous solid phases.

A Fast Fourier Transform (FFT) formulation \cite{eshelby1957determination,eshelby1959elastic, moulinec1994fast, moulinec1998numerical} is used to estimate effective properties. 
FFT-based methods are particularly well suited to voxelized microstructures because they operate directly on regular grids and generally provide an efficient compromise between computational cost and accuracy \cite{Alavoine2020b, OlarteGarzon2027, Schneider2021}.
With the infinite phase contrast of porous media, however, the local fields display spurious oscillations near the phase boundaries \cite{Alavoine2020b, Mahmood2018, Dong2019, Moisan2011, Hovden2015}.
Here, these oscillations are reduced by replacing the sharp interface with a diffuse one spanning a few voxels \cite{Moisan2011,Hovden2015}, so that the microstructure is no longer described by binary values, but composed of greyscale values. 

This contribution first introduces a formulation of the greyscale FFT-based method in Section \ref{Section FFT}. 
Then, the numerical model and the tests conducted are presented in Section \ref{Section Numerical Model}. 
Finally, the obtained results are described in Section \ref{Section Result} and a discussion is proposed in Section \ref{Section Discussion}.


\section{Greyscale FFT homogenization}
\label{Section FFT}

\subsection{Thermo-poroelasticity constitutive framework}

The behavior of a saturated porous solid is defined by the constitutive equations formulated in Equations \ref{Eq Poromechanics}-\ref{Eq Fourier} \cite{Coussy2004}.
The thermoporoelastic law, Darcy’s law, and Fourier’s law are considered at each point $\boldsymbol{x}$ of the microstructure.

\begin{align}
    \boldsymbol{\sigma}(\boldsymbol{x}) &= \pmb{\mathbb{C}}(\boldsymbol{x}):\boldsymbol{\epsilon}(\boldsymbol{x}) + \boldsymbol{B}(\boldsymbol{x})\cdot u(\boldsymbol{x}) + \pmb{\mathcal{C}}(\boldsymbol{x})\cdot \theta(\boldsymbol{x}) \label{Eq Poromechanics}\\
    \boldsymbol{q^u}(\boldsymbol{x}) &= -\frac{\rho}{\eta}\,k^{phase}(\boldsymbol{x})\cdot \boldsymbol{\nabla} u(\boldsymbol{x}) \label{Eq Darcy}\\
    \boldsymbol{q^\theta}(\boldsymbol{x}) &= -\lambda^{phase}(\boldsymbol{x})\cdot\boldsymbol{\nabla} \theta(\boldsymbol{x}) \label{Eq Fourier}
\end{align}
where $\boldsymbol{\sigma}$ is the stress tensor, $\pmb{\mathbb{C}}$ is the elasticity tensor defined by the intrinsic Young modulus $E^{phase}$ and the intrinsic Poisson ratio $\nu^{phase}$, $\boldsymbol{\epsilon}$ is the strain tensor, $\boldsymbol{B}=B^{phase}\cdot\pmb{\mathcal{I}}$ with $B^{phase}$ the intrinsic Biot coefficient and $\pmb{\mathcal{I}}$ the identity tensor, $u$ is the pore pressure, $\pmb{\mathcal{C}}=\alpha^{phase}\cdot\pmb{\mathbb{C}}:\pmb{\mathcal{I}}$ with $\alpha^{phase}$ the intrinsic dilatation coefficient, and $\theta$ is the temperature change.
Concerning fluid transport, $\boldsymbol{q^u}$ is the mass flux of the fluid, $\rho$ is the density of the fluid, $\eta$ is the viscosity of the fluid, and $\frac{\rho}{\eta}k^{phase}$ is the hydraulic diffusivity. 
Similarly, $\boldsymbol{q^\theta}$ is the heat flux and $\lambda^{phase}$ is the intrinsic thermal conductivity. 

\subsection{The Fast Fourier Transform}

This Section presents a summary of the more detailed formulation depicted in \cite{OlarteGarzon2027}.
The method represents a heterogeneous material through a periodic unit cell discretized into a regular grid of material points with spatially varying properties. 
Microscopic fields are mapped onto this grid, and the FFT is employed to solve a single integral equation. 
The problem composed of the balance equations and the constitutive laws described in Equations \ref{Eq Poromechanics}-\ref{Eq Fourier} is defined for a periodic domain $\Omega$ and solved locally.
In particular, this domain is subjected to a macroscopic solicitation (mechanical strain $\Strain$, change in pore pressure/temperature $\langle u \rangle$/$\langle \theta \rangle$, or gradient of pore pressure/temperature $\langle\boldsymbol{\nabla}u\rangle$/$\langle\boldsymbol{\nabla}\theta \rangle$) applied at the scale of the sample, and the resulting strain $\strain(\x)$ and gradient of pore pressure/temperature $\boldsymbol{\nabla}u(\x)$/$\boldsymbol{\nabla}\theta(\x)$ locally fluctuate about their macroscopic counterpart.

\emph{Moulinec and Suquet} \cite{moulinec1994fast, moulinec1998numerical} solved the local problem by introducing a homogeneous reference material of arbitrary properties. This reference medium is used to quantify the local fluctuations induced by the heterogeneities, which are measured relative to the field of the homogeneous case. The result is an implicit integral equation known as the Lippmann-Schwinger equation which introduces the Green’s function $\green^0$ and reads in a generic form as:

\begin{equation}
	\label{Lippmann-Schwinger}
\grad{\psi(\x)} = - \left[\green^0 \star \left(\tenone{z} - \tenone{z}^0\right)\right](\x) + \tenone{\Psi}
\end{equation}

\noindent where $\psi$ stands for displacement, pressure, or temperature, and $\tenone{\Psi}$ stands for their respective macroscopic gradient.
$\tenone{z}(\x)$ stands for stress, fluid flux or heat flux in the domain, and $\tenone{z}^0(\x)$ refers tothe homogeneous reference material of arbitrary properties $\pmb{\mathbb{C}}^0$, $k^0$ or $\lambda^0$.
$\star$ is the convolution product that is evaluated in Fourier space, 
where the operator $\green^0$ is explicitly known and varies with the equation solved (see Appendix A from \cite{OlarteGarzon2027}). 
The reader is referred to recent reviews \cite{Schneider2021, Lucarini2022} for a more detailed description of this numerical technique. Regardless of spatial discretization, the resulting Lippmann-Schwinger equation cannot be solved in closed form and requires an iterative
algorithm \cite{willot2015fourier}. 
This method follows the basic scheme proposed by \emph{Moulinec and Suquet} \cite{moulinec1994fast, moulinec1998numerical}, which solves the Lippmann-Schwinger equation through a fixed-point iteration equivalent to a Neumann series.
It is important to specify that the number of iterations can become excessive for large contrasts, as is the case herein. Thus, some authors have focused on developing equivalent algorithms that can be used to face this limitation \cite{eyre1999fast, monchiet2012polarization, schneider2017fft,schneider2019barzilai, dolbeau2024accelerating, sab2024fft}. 
In particular, the so-called adaptive Eyre–Milton (AEM) scheme proposed by \emph{Sab et al.} \cite{sab2024fft} is employed in the following to determine the solution of Equation \ref{Lippmann-Schwinger}.
The convergence criteria of this estimation are based on the normalized error in compatibility and the normalized error in equilibrium of the solution; see \cite{sab2024fft} for further details.
In particular, the solver tolerance has been fixed ($=0.002$) during preliminary investigations.

This iterative scheme remains meaningful even in the notoriously difficult case of heterogeneous materials that contain multiple species in their microstructure.


\section{Numerical implementation}
\label{Section Numerical Model}

\begin{figure}[pos=h]
    \centering
    \includegraphics[width=0.8\linewidth]{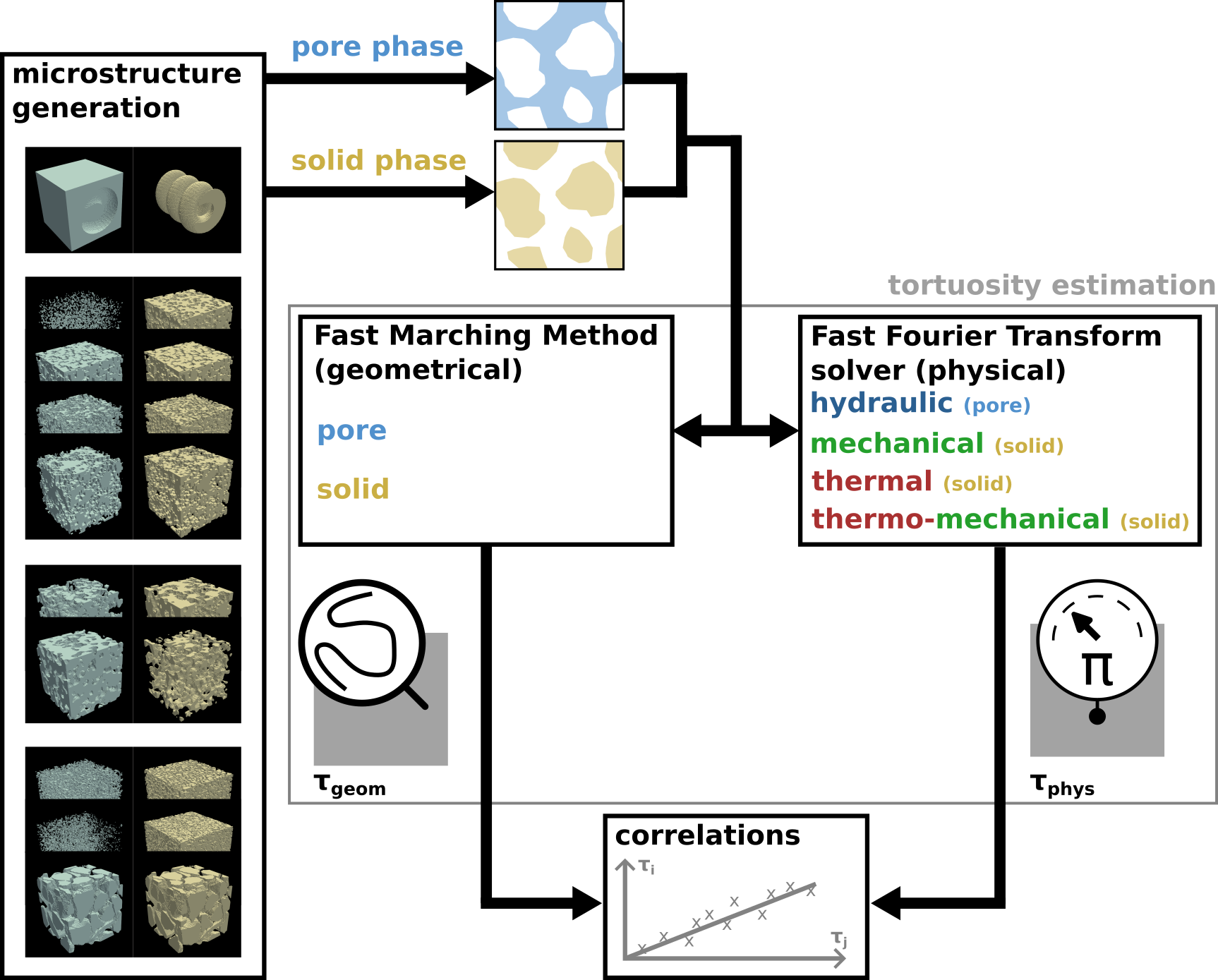}
    \caption{Framework of the contribution: a porous microstructure is generated and characterized with a fast marching method and an FFT approach.}
    \label{Figure Framework}
\end{figure}

The global framework of this contribution is depicted in Figure \ref{Figure Framework}.
A catalogue of microstructures is generated to be then characterized through different geometrical and physical methods. 
We restrict our investigation domain to two-phase samples (pore and solid) and investigate potential correlations between resulting tortuosities.
This numerical laboratory approach is regularly employed in the literature \cite{Gaiselmann2014,Stenzel2016,Stenzel2017,Neumann2020} to formulate prediction laws between the geometrical morphology of the microstructure and the physical properties of the sample.
The different steps of this algorithm are presented in detail in the following Subsections.
All the scripts employed herein are available online \cite{GithubLink, GithubFFT} and the data is available upon reasonable request.

\subsection{Generation of the microstructures}
\label{SectionAlgorithm Generation}

For the generation of the synthetic rocks, a multitude of algorithms are explored with a wide domain of generation parameters, with particular focus on the porosity of the microstructure, a first order control of effective properties \cite{Brigaud1989, Baud2014, Hommel2018, Carbillet2021}.
Particular attention is paid to respecting the Representative Elementary Volume assumption (each microstructure consists of a  $150\times150\times150$ voxel domain).
Thus, up to three repetitions are conducted with a given set of generation parameters to determine a representative behavior \cite{Loyola2021, Zwarts2024}.
We describe in the following the employed generation algorithms (available online \cite{GithubLink}), which can be gathered into four main families. 
The geometries of the microstructure have been modified to respect a periodicity, verifying the foundation of the FFT approach.

\subsubsection{The theoretical geometry family}
\label{Subsection theoretical family}

The first family consists of using simple shapes that can be described with a mathematical function. 
For instance, a spherical/cylindrical/rectangular pore can be included in the solid matrix. 
The investigation domain can even be extended by considering a spiral for the pore inclusion or the solid matrix.

In this contribution, this family is explored by the following algorithms of generation:
\begin{itemize}
    \item spiral: a sphere with a given radius is employed to determine the pore phase. This sphere center moves along a spiral shape with a given chord length following the z-axis.
    \item spiral-inv: the pore and the solid phases are inverted from the spiral generation algorithm.
\end{itemize}


\subsubsection{The random addition/subtraction family}

The second family consists of adding/removing an elementary shape, which is randomly located in the study domain. 
For instance, this elementary shape can be a sphere/cube/rectangle/cross with a given size or following a parametrized size distribution.
It is worth noting that an overlap between the successive additions/subtractions may be avoided (or not).

The members of this family can offer simple approximations of real rocks or be used to explore exotic microstructures, by considering various elementary elements (a word or a complex shape, for instance).

In this contribution, this family is explored by the following algorithms of generation:
\begin{itemize}
    \item sphere-add: the position of an elementary sphere is randomly selecting in the domain. This sphere is used to define the solid phase. This operation is repeated until reaching the target porosity.
    \item sphere-rem: the position of an elementary sphere is randomly selecting in the domain. At the difference of the morphological sphere-add, this sphere is used to define the pore phase. This operation is repeated until reaching the target porosity.
    \item cube-add: same as the generation algorithm sphere-add except that the elementary shape is a cube.
    \item cross-add: same as the generation algorithm sphere-add except that the elementary shape is seven cubes to form a cross in the three directions.
    \item rect-add: same as the generation algorithm sphere-add except that the elementary shape is a cube. This pattern allows the exploration of anisotropic microstructure.
    \item navier: same as the generation algorithm sphere-add except that the elementary shape is the word NAVIER. This pattern allows the exploration of anisotropic and extremely exotic microstructure. 
\end{itemize}

\subsubsection{The controlled addition/subtraction family}

Here we add or remove shapes at positions that follow a given pathway or distribution.
Compared to the previous family, the succession of the addition/subtraction operations is correlated.
This family contains for instance a snake function that generates a trail of pores/solids, or the function \emph{porespy.blobs}, which generates structures through a smoothed Gaussian random field.

Similar to the random addition/subtraction family, the members of this family can be used for modeling real rocks.
Thanks to the smoothing operation that defines this family, the geometries are less angular than the ones which are part of the uncontrolled family.

In this contribution, this family is explored by the following algorithms of generation:
\begin{itemize}
    \item snake: the pore space is determined by the cumulative domain of elementary spheres. The positions of the spheres follow a trail affected by a certain degree of noise.
    \item blob: a smoothed Gaussian random noise is applied in the microstructure. A threshold is determined to determine the pore and the solid phase in order to respect the target porosity. 
\end{itemize}

\subsubsection{The CT-scan-based family}
\label{Subsection CT-scans family}

The last family includes the microstructures generated from computed tomography scans of real rocks. 
Indeed, a multitude of databases exists online, such as \emph{The Sand Atlas} \cite{SandAtlas2022} or the \emph{Imperial College Consortium On Pore-Scale Modelling and Imaging} \cite{Imperial2007}.
Subsequently, these CT-derived microstructures can be modified with the Python function \emph{scipy.ndimage.binary\_dilation/binary\_erosion} to adjust the porosity of the sample.

The members of this family represent the most realistic microstructures for rocks.
However, the range of variations in the geometry that can be explored is limited to the available data.

In this contribution, this family is explored by the following algorithms of generation:
\begin{itemize}
    \item sandatlas: microstructures extracted from the database \emph{The Sand Atlas} \cite{SandAtlas2022} are used.
    \item imperial: microstructures extracted from the database \emph{Imperial College Consortium On Pore-Scale Modelling and Imaging} \cite{Imperial2007} are used.
    \item imperial-pp: microstructures from the morphological algorithm imperial are modified with dilation/erosion procedures to reach a given porosity.
    \item imperial-inv: the pore and the solid phases of microstructures from the morphological algorithm imperial are inverted.
    \item sintered: microstructures extracted from scans of sintered glass beads are used.
    \item sintered-pp: microstructures from the morphological algorithm sintered are modified with dilation/erosion procedures to reach a given porosity.
    \item sintered-inv: the pore and the solid phases of microstructures from the morphological algorithm sintered are inverted.
\end{itemize}

\subsection{Computation of tortuosities}
\label{Section Generation Def Tortuosities}

At this stage of the global framework, the microstructures are binary (0 for the pore and 1 for the solid) and the geometrical characterization, including the determination of the solid and pore tortuosities, is conducted.
By definition, see Eq. \ref{Eq tau geom}, this morphometer is the ratio of the effective path length $L^{phase}$ to the direct path length $L^0$ \cite{Holzer2023}.
While the direct path length is associated with the domain size, the effective distance is computed for both phases using a fast marching method, thereby defining tortuosity in a geodesic sense.
We note that other definitions exist, such as the medial axis tortuosity or the percolation path tortuosity, see \cite{Holzer2023} for a comprehensive review.
It has been shown that this geodesic tortuosity performs better in the prediction of the sample parameters \cite{Stenzel2016}.
This operation is repeated in the three main directions of the microstructure.

\begin{equation}
    \tau_{geom}^{phase} = L^{phase}/L^0 \label{Eq tau geom}
\end{equation}

It is essential to specify that this definition of tortuosity is limited to connected phases, and non-percolating geometries are discarded from the estimation. 

\subsection{Greyscale interface smoothing}
\label{greyscale}

Subsequently, the binary values are smoothed with a greyscale at the interface in order to limit the FFT-induced instabilities. 
To do so, a signed-distance to the interface $d$ is computed with the Python function \emph{skfmm.distance} \cite{GithubScikit}.
Equation \ref{Eq pixel value} relates this distance to the grey level $\pi$ employed in the description of the microstructure.
After this operation, the microstructure is no longer binary but composed of greyscale values.

\begin{equation}
    \pi(\boldsymbol{x}) = 
    \begin{cases}
     0 & \text{ in the pore ($d(\boldsymbol{x})<-w/2$)}\\
     0.5 + d(\boldsymbol{x})/w & \text{ in the interface ($-w/2<d(\boldsymbol{x})<w/2$)}\\
     1 & \text{ in the solid ($w/2<d(\boldsymbol{x})$)}
    \end{cases}
    \label{Eq pixel value}
\end{equation}
where $w$ is the interface width. 
A compromise has been made between the FFT-induced artifacts and the respect of a sharp phase limits with an interface width of 4 voxels.
An example of the influence of this interface width on the existence of artefacts in the subsequent FFT results, induced by high contrasts, is discussed in \ref{Section interface width}.
The volume percentage of the interface fluctuates with the specific surface of the microstructure.

After this step, the porosity of the microstructure is re-evaluated with the mean of the greyscale values $\langle1-\pi\rangle$. 
For most of the microstructures in the database, the variation of the porosity is negligible $(<0.01)$.
If this variation exceeds a threshold $(=0.05 \text{ herein})$, the microstructure is excluded from the investigation of interpolation between the geometrical and physical tortuosities conducted in Section \ref{Section geom phys tau}.
Note however that it is still considered for the investigation on the interpolation between the geometrical tortuosities (Sections \ref{Section geom geom tau}) and for the investigation on the interpolation between the physical tortuosities (Section \ref{Section phys phys tau}).

\subsection{Effective properties through multiphysical loadings}
\label{effective_properties}

Once these microstructures are generated, the multiphysical loadings described in Section \ref{Section Young}-\ref{Section Diffusion} are applied to determine the properties at the sample scale using the FFT-based solver previously introduced.
Subsequently, physical tortuosities are evaluated, following their definition in Eq. \ref{Eq tau phys pore} and \ref{Eq tau phys solid} \cite{Holzer2023}.
These morphometers will be compared in Section \ref{Section Result} to the ones based on the geometry of the microstructure, available in Equation \ref{Eq tau geom}.

\begin{align}
    \tau_{phys}^\Pi &= \sqrt{\frac{\Pi^{phase}\,\phi}{\Pi^{eff}}} &\text{for pore mechanisms} \label{Eq tau phys pore}\\
                &= \sqrt{\frac{\Pi^{phase}\,(1-\phi)}{\Pi^{eff}}} &\text{for solid mechanisms} \label{Eq tau phys solid} 
\end{align}
where $\Pi^{phase}$ is the property of the reference (the intrinsic value of the involved phase can be employed), $\Pi^{eff}$ is the evaluated effective property of the sample, and $\phi$ is the porosity of the microstructure.

\subsubsection{Mechanical oedometer test}
\label{Section Young}

The effective Young modulus $E^{eff}$ is interpolated from an oedometric loading condition in the direction $i$.
The macroscopic loading consists of a uniaxial strain $\Strain_{ii} = 0.1$ with a prevention of deformation on the sides of the sample $\left(1-\delta_{ij}\right)\,\Strain_{jj} = 0.0$ (the $j$ repetition is not a summation; it corresponds to the direction $j$ versus the loading direction $i$). 
The angular distortions are also prevented $\left(1-\delta_{kl}\right)\,\Strain_{kl} = 0.0$. 
By assuming linear elasticity in the material behavior, the amplitude of the solicitation does not affect the results. 
The effective oedometric modulus $E^{oedo,\,eff}_i$ can be interpolated from the relation \ref{Young Oedometric Interpolation}.
This operation is repeated for the three directions $i$.


\begin{equation}
    \Stress_{ii} = E^{oedo,\,eff}_i\times \Strain_{ii}
    \label{Young Oedometric Interpolation}
\end{equation}
where $\Stress_{ij}$ is the mean stress tensor in the domain.

Knowing the stress changes on the sides of the sample which are parallel to the loading and fixed in displacement, we can first evaluate the coefficient $k_{0,\,i}$ through the relation $k_{0,\,i}=\sum\limits_j\left(1-\delta_{ij}\right)\,\sigma_{j}\,/\, 2\,\sigma_i$, where $\sigma_{k}$ is the average of the normal stress on the normal faces $k$.
Subsequently, the Poisson ratio $\nu_i^{eff}$ can be determined through the relation \ref{Poisson Oedometric Interpolation}.
This definition is valid for materials that are isotropic or transversely isotropic with respect to the loading direction. 

\begin{equation}
    \nu_i^{eff} = \frac{k_{0,\,i}}{1+k_{0,\,i}}=\frac{\left(1-\delta_{ij}\right)\,\sigma_{j}\,/\, 2}{\sigma_i+\left(1-\delta_{ij}\right)\,\sigma_{j}\,/\, 2}
    \label{Poisson Oedometric Interpolation}
\end{equation}

Finally, the effective Young modulus of the sample is determined through the relation \ref{Young 2 Interpolation}.

\begin{equation}
    E_i^{eff} = E^{oedo,\,eff}_i\,\frac{(1+\nu_i^{eff})(1-2\,\nu_i^{eff})}{1-\nu_i^{eff}}
    \label{Young 2 Interpolation}
\end{equation}

Then, the physical tortuosity for the Young modulus can be computed through the Equation \ref{Eq tau phys solid} with the intrinsic value corresponding to the Young modulus of the solid phase, see Table \ref{Table Intrinsic Parameters}.

On the contrary, no physical tortuosities are defined for the Poisson ratio. 
Indeed, Poisson ratio involves two directions, which remains ambiguous compared to the seminal notion of tortuosity based on a unique direction.

\subsubsection{Mechanical isotropic test}
\label{Section Bulk}

Similar to the Young modulus, a second elastic parameter, the bulk modulus $K^{eff}$, can be determined through an isotropic loading test.
A volumetric deformation $\Strain_{v}=\Strain_{xx}+\Strain_{yy}+\Strain_{zz}=0.1$ with $\Strain_{xx}=\Strain_{yy}=\Strain_{zz}$ is applied to the sample, preventing angular distortions $\left(1-\delta_{ij}\right)\,\Strain_{ij} = 0.0$
The consequence of this deformation is an increase in the mean stress $\langle p \rangle=\frac{\Stress_{xx} + \Stress_{yy} + \Stress_{zz}}{3}$ in the sample.
Subsequently, the effective bulk modulus $K^{eff}$ at the sample scale can be interpolated from Equation \ref{Bulk Interpolation}:


\begin{equation}
    \langle p \rangle = K^{eff}\times \Strain_v
    \label{Bulk Interpolation}
\end{equation}

Then, the physical tortuosity for the bulk modulus can be calculated through the Equation \ref{Eq tau phys solid} with the intrinsic value corresponding to the bulk modulus of the solid phase, see Table \ref{Table Intrinsic Parameters}.

\vskip\baselineskip

In principle, our approach would allow simulation of additional mechanical tests, such as simple shear or triaxial compression.
These complementary loading paths could inform an additional shear-based physical tortuosity. 
Following the argument on the Poisson ratio, we chose not to pursue this here, because shear behavior involves two directions, which remains ambiguous compared to the seminal notion of tortuosity based on a unique direction.

\subsubsection{Hydro-mechanical or thermo-mechanical pressurization test}
\label{Section Biot Dilatation}

It appears from Equation \ref{Eq Poromechanics} that the Biot coefficient $B^{eff}$ and the coefficient $\mathcal{C}^{eff}$ can be determined through similar constitutive relations \eqref{Biot Interpolation} and \eqref{Dilatation Interpolation}.
The pore pressure $u$ or the temperature $\theta$ is increased, reaching $1$ Pa or $1$ K, to induce a coupled mechanical loading in the sample. 
During the loading, the mean deformation of the sample is prevented $\Strain_{ij}=0$.
The main consequence of this hydraulic/thermal solicitation is an increase in the mean stress $\langle p \rangle$ in the sample.


\begin{align}
    \langle p \rangle &= -B^{eff}\times u \Big|_{\Strain_{ij},\:\theta=0}
    \label{Biot Interpolation}\\
      \langle p \rangle &= -\mathcal{C}^{eff}\times \theta  \Big|_{\Strain_{ij},\:u=0}
    \label{Dilatation Interpolation}
\end{align}

Then, a physical tortuosity for the coefficient $\mathcal{C}^{eff}$ can be defined through the Equation \ref{Eq tau phys solid} with corresponding coefficient of the solid phase $\mathcal{C}^{phase}=\alpha^{phase}\frac{E^{phase}}{1-2\,\nu^{phase}}$.
This loading path can be employed to validate the method based on the thermo-poroelasticity relation.

It has been decided not to define physical tortuosity for the Biot coefficient, as it remains more challenging. 
Indeed, the mechanisms underlying hydraulic pressurization involve both the solid phase (stress transmission) and the pore phase (stress application), and this dual-domain activation eliminates the concept of tortuosity.

To obtain physical tortuosity, the complementary phase must act as an inclusion, thereby deviating the direct transmission path.
For the thermo-mechanical pressurization, dilation is applied on the solid solely, pore does not participate in the stress transmission and acts as an inclusion.
At the opposite, the hydro-mechanical pressurization implies a increase of the fluid pressure; the stress transmits in the solid and the pore is not an inclusion but a stress application domain.
This absence of deviation implies that stress transmission remains direct in the solid phase.

\subsubsection{Hydraulic or thermal diffusion tests}
\label{Section Diffusion}

It appears from the Equations \ref{Eq Darcy} and \ref{Eq Fourier} that the hydraulic diffusivity $\frac{\rho}{\eta}k^{eff}$ and the thermal conductivity $\lambda^{eff}$ can be determined with a similar method, as the equations describe diffusive problems.
A mean gradient $\langle\boldsymbol{\nabla}u\rangle$ or $\langle\boldsymbol{\nabla}\theta\rangle$ of $1$ Pa/voxel or K/voxel is imposed at the scale of the sample for the pore pressure or the temperature in the direction $i$. 
At the same time, the normal hydraulic and thermal flux is prevented on the lateral faces.
The main consequence of this gradient application is a mean flux $\langle\boldsymbol{q^u}\rangle$ or$\langle\boldsymbol{q^\theta}\rangle$ in the sample. Then, the hydraulic diffusivity $k^{eff}$ and the thermal conductivity  $\lambda^{eff}$ can be determined at the sample scale from the Equations \ref{Eq Darcy} and \ref{Eq Fourier}, considering the mean values in the domain.
This operation is repeated for the three directions $i$.


Then, a physical tortuosity for the hydraulic diffusion can be defined through Equation \ref{Eq tau phys pore} with the intrinsic value of the pore phase, see Table \ref{Table Intrinsic Parameters}.
In the same vein, a physical tortuosity for the thermal coefficient can be defined through the Equation \ref{Eq tau phys solid} with the intrinsic value of the solid phase, see Table \ref{Table Intrinsic Parameters}.


\section{Numerical applications and results}
\label{Section Result}

In the context of the global framework depicted in Figure \ref{Figure Framework}, we limit our constitutive model to linear elasticity.
Thus, the intrinsic properties of the solid and the pore phases, which are listed in Table \ref{Table Intrinsic Parameters}, can be normalized values of the parameters.
For applications to realistic cases, and since all constitutive relations considered in this study are linear, these normalized values can be scaled with the intrinsic phase parameters of real rocks. 
The interface material ($0<\pi<1$) is considered to be a mixed material between the pore and the solid phases.
The properties of the interface material are obtained with a Voigt hypothesis: $\Pi(\pi)=(1-\pi)\,\Pi_{pore} +\pi\,\Pi_{solid}$.
Similarly, the amplitude of the loadings described in Sections \ref{Section Young}-\ref{Section Biot Dilatation} does not affect the results.
The parameters $\rho=$ 1000 kg/m$^3$ and $\eta=$ 0.002 Pa$\cdot$s for the fluid filling the porosity have been employed in Equation \ref{Eq Darcy}.

\begin{table}[pos=h]
    \centering
    \caption{Definition of the intrinsic parameters of the solid and pore phases.}
    \begin{tabular}{|l|c|c|}
        \hline
        Properties & solid & pore \\
        \hline
        Young modulus $E^{phase}$ (Pa) & 1 & 0 \\
        \hline 
        Poisson ratio $\nu^{phase}$ (-) & 0.3 & 0 \\
        \hline
        Biot coefficient $B^{phase}$ (-) & 0 & 1 \\
        \hline
        thermal dilatation coefficient $\alpha^{phase}$ (1/K) & $0.05$ & 0 \\
        \hline
        hydraulic permeability $k^{phase}$ (m$^2$) & 0 & 1 \\
        \hline
        thermal conductivity $\lambda^{phase}$ (W/(m$\cdot$K)) & 1 & 0 \\
        \hline
    \end{tabular}
    \label{Table Intrinsic Parameters}
\end{table}

\vskip\baselineskip

In total, 330 microstructures generated through 17 different algorithms were investigated, see Table \ref{tab summary domain}. 
Even if this number is far from the 8119 samples used in \cite{Stenzel2017}, it represents a sizable set compared with similar datasets in the literature  \cite{Lindqwister2025, Zwarts2027, Gaiselmann2014, Stenzel2016}.
This sampling allows us to conduct more than 3100 multiphysical loadings.

\begin{table}[pos=h]
    \centering
    \caption{Summary of the domain of simulated synthetic microstructures (grouped by microstructure families).}
    \begin{tabular}{|l|c|c|c|c|}
        \hline 
        Generation algorithm & Number of microstructures (-) & $\phi$ range (-) & $\tau^{solid}_{geom}$ range (-) &  $\tau^{pore}_{geom}$ range (-) \\
        \hline
        spiral & 32 & [0.2 - 0.4] & [1.01 - 1.12] & [1.04 - 9.92] \\
        spiral-inv & 32 & [0.6 - 0.8] & [1.04 - 9.92] & [1.01 - 1.12] \\
        \hline
        sphere-add & 25 & [0.2 - 0.7] & [1.04 - 2.33] & [1.11 - 2.44] \\
        sphere-rem & 35 & [0.1 - 0.9] & [1.03 - 2.04] & [1.04 - 2.46] \\
        cube-add & 7 & [0.1 - 0.4] & [1.08 - 1.20] & [1.17 - 1.97] \\
        rect-add & 2 & [0.1 - 0.1] & [1.03 - 1.11] & [1.16 - 1.67] \\
        cross-add & 21 & [0.1 - 0.7] & [1.03 - 1.93] & [1.07 - 2.08] \\
        navier & 4 & [0.4 - 0.5] & [1.04 - 1.80] & [1.02 - 1.33] \\
        \hline
        snake & 32 & [0.1 - 0.9] & [1.03 - 2.04]& [1.04 - 2.07] \\
        blob & 57 & [0.1 - 0.8] & [1.03 - 1.82] & [1.06 - 1.87]\\
        \hline
        sandatlas & 1 & [0.4 - 0.4] & [1.29 - 1.36] & [1.17 - 1.20] \\
        imperial & 22 & [0.1 - 0.5] & [1.05 - 1.24] & [1.18 - 2.33] \\
        imperial-pp & 7 & [0.4 - 0.5] & [1.18 - 1.28] & [1.25 - 1.37] \\
        imperial-inv & 22 & [0.5 - 0.9] & [1.18 - 2.33] & [1.05 - 1.24] \\
        sintered & 5 & [0.3 - 0.4] & [1.07 - 1.16] & [1.35 - 2.22]\\
        sintered-pp & 21 & [0.3 - 0.6] & [1.04 - 2.42] & [1.14 - 2.78] \\
        sintered-inv & 5 & [0.6 - 0.7] & [1.35 - 2.22] & [1.07 - 1.16]\\
        \hline
    \end{tabular}
    \label{tab summary domain}
\end{table}

We then apply the workflow described in Section \ref{Section Numerical Model} to analyze these microstructures. Section \ref{Section all tau} provides a global overview of the links between the tortuosities, while Sections \ref{Section geom geom tau}-\ref{Section phys phys tau} present a selection of established correlations between the distinct tortuosities.


\subsection{Overview of the links between the tortuosities}
\label{Section all tau}

\begin{figure}[pos=h]
    \centering
    \includegraphics[width=0.9\linewidth]{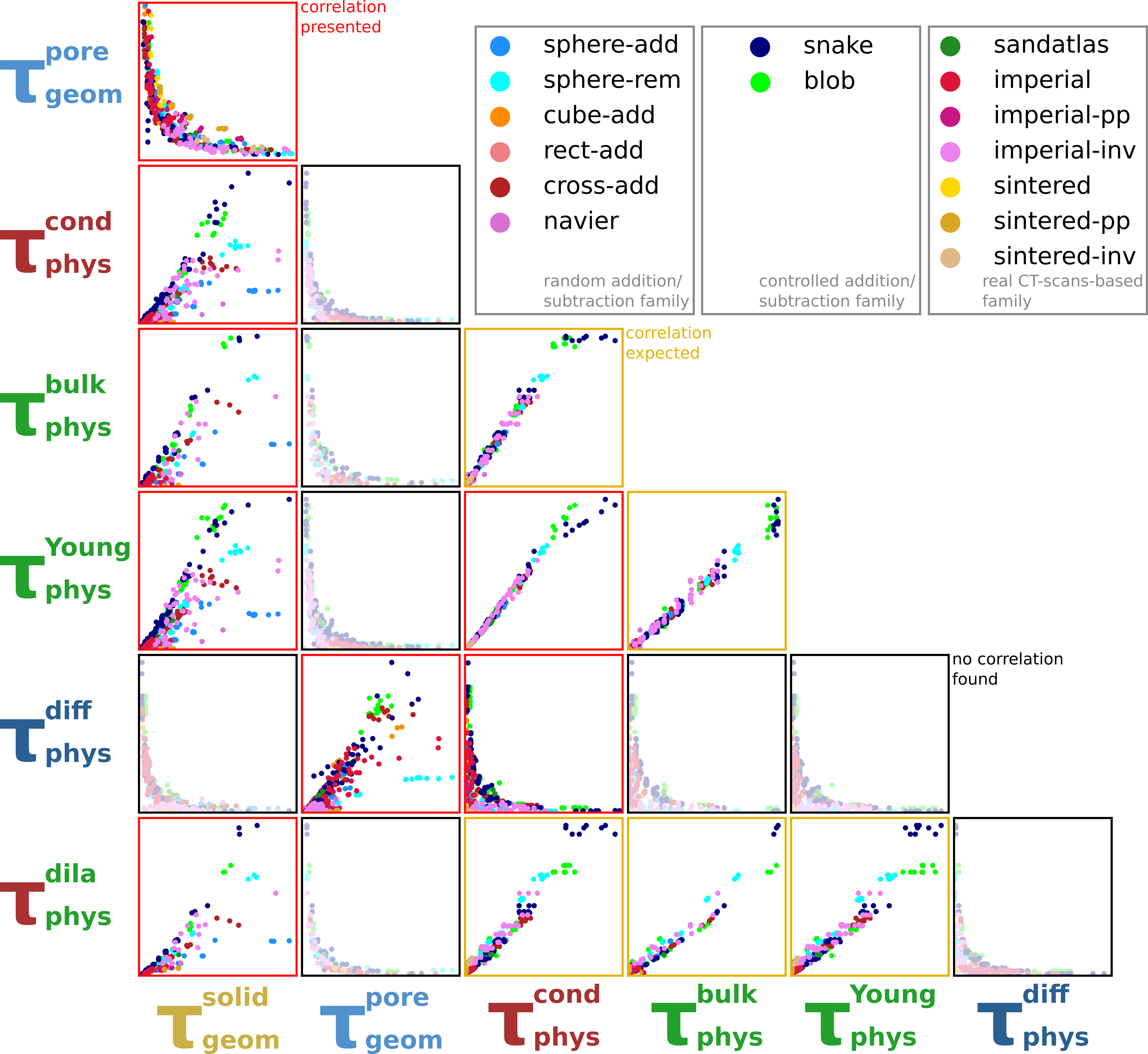}
    \caption{Summary of the tortuosities obtained and their potential relations (all axes have similar scales and start at 1.0). Subplots with red frames are discussed further separately. Subplots with yellow frames show expected correlations arising from constitutive relations, while black frames indicate that no correlation was found.}
    \label{Figure Summary Correlations}
\end{figure}

Figure \ref{Figure Summary Correlations} summarizes the results obtained by our framework.
Among the presented correlations, only a restricted selection, shown with a red frame in Figure \ref{Figure Summary Correlations}, is analyzed in detail in the following Sections \ref{Section geom geom tau}-\ref{Section phys phys tau}.
Conversely, some correlations established with our framework are rather trivial, which are indicated with a yellow frame.
For instance, a linear correlation between the tortuosities based on the Young modulus $\tau_{phys}^{Young}$ and the bulk modulus $\tau_{phys}^{bulk}$ arises from the constitutive relationship $K^{eff} = \frac{E^{eff}}{3\:(1-2\,\nu^{eff})}$, and the fact that the variation of the computed Poisson ratios for the samples $\nu^{eff}$ remained negligible in the database.
In the same note, the linear correlation between $\tau_{phys}^{dila} and \tau_{phys}^{bulk}$ was expected as the coefficient $\mathcal{C}$ and the bulk modulus are related through the relation $\mathcal{C}^{eff}=3\,\alpha^{eff}\cdot K^{eff}$.
By the combination of these expected correlations, the plot $\tau_{phys}^{Young}$-$\tau_{phys}^{dila}$ is ignored.
Additional relations could be set aside with the observation of the established linear correlation between the tortuosities based on the thermal conductivity $\tau_{phys}^{cond}$ and the Young modulus $\tau_{phys}^{Young}$ (see Section \ref{Section phys phys tau}).
Thus, the relations $\tau_{phys}^{cond}$-$\tau_{phys}^{bulk}$ and $\tau_{phys}^{cond}$-$\tau_{phys}^{dila}$ were expected.
On the remaining plots in Figure \ref{Figure Summary Correlations}, indicated by a black frame, no clear correlations were found.

\newpage 

\subsection{Geometrical tortuosities of solid and pore spaces}
\label{Section geom geom tau}

\begin{figure}[pos=h]
    \centering
    \includegraphics[width=0.7\linewidth]{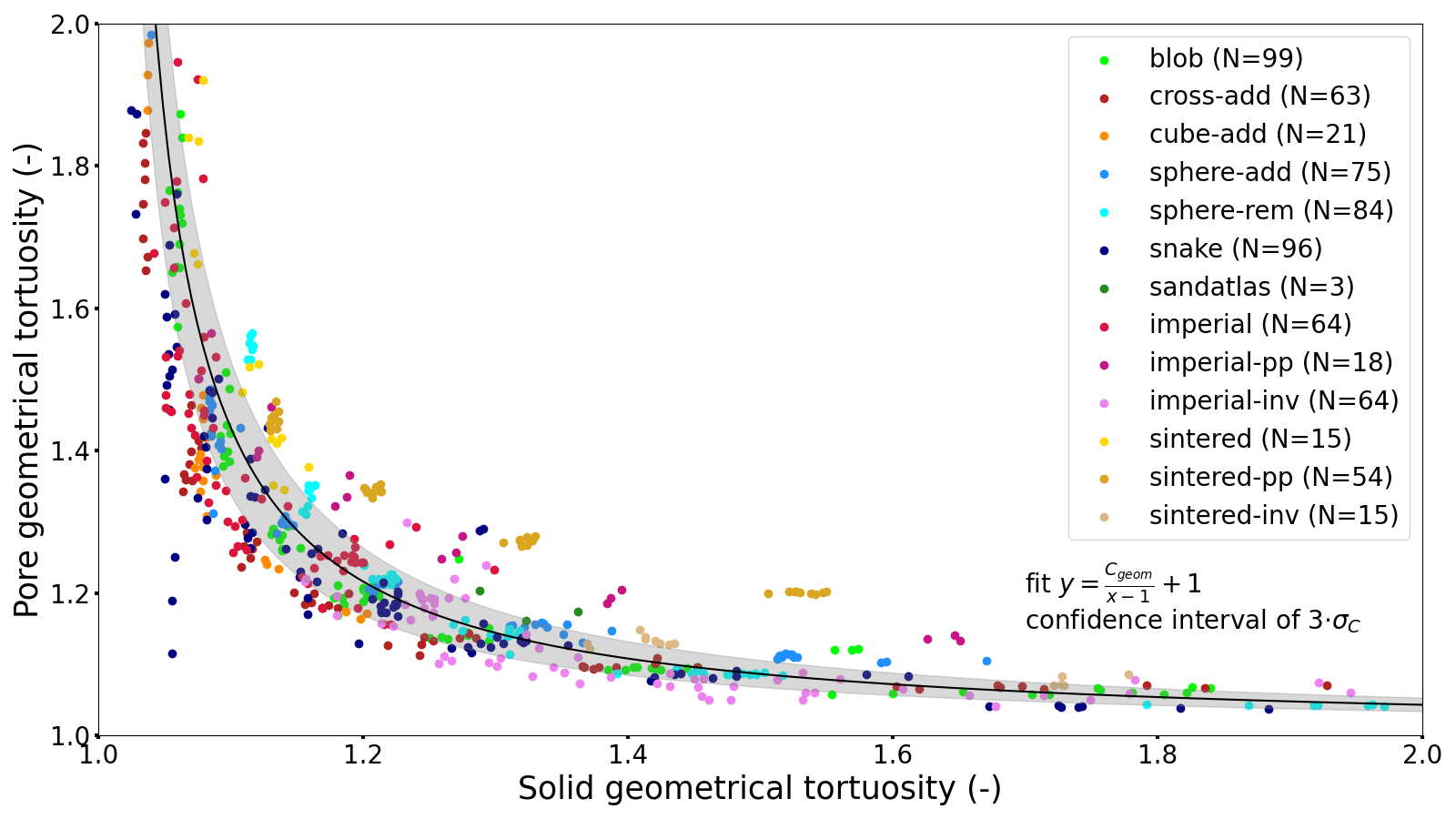}
    \caption{Correlation between the geometrical tortuosity of the solid phase and the geometrical tortuosity of the pore phase, using an empirical equation with the fitted value $C_{geom}= 0.0433$.}
    \label{Figure tau geom tau geom}
\end{figure}

First, we analyze the relation between the two geometrical tortuosities $\tau_{geom}^{solid}$ and  $\tau_{geom}^{pore}$.
These two morphometers appear correlated in Figure \ref{Figure tau geom tau geom}.
Herein, we introduce the expression $\tau_{geom}^{pore}=\frac{C_{geom}}{\tau_{geom}^{solid}-1}+1$, which fits well the simulation results, and the best-fit value of the coefficient $C_{geom}\;(=0.0433)$ was determined by a least square error method.

\newpage

\subsection{Geometrical - Physical tortuosities}
\label{Section geom phys tau}

\begin{figure}[pos=h]
    \centering
    \includegraphics[width=0.9\linewidth]{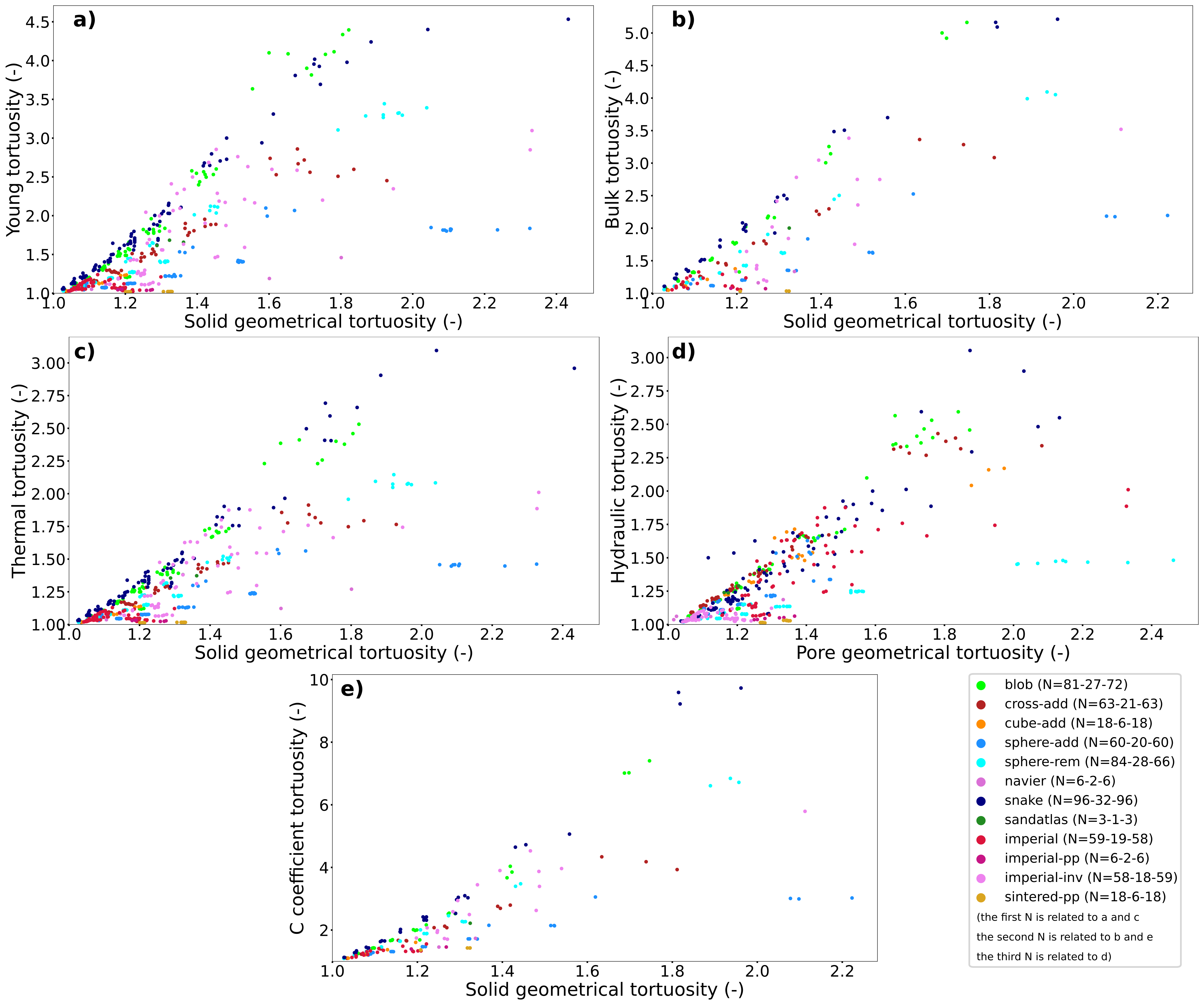}
    \caption{Correlation between the geometrical tortuosity $\tau_{geom}^{phase}$ and the physical tortuosity $\tau_{phys}^\Pi$: a) solid - Young modulus, b) solid - bulk modulus, c) solid - thermal conductivity, d) pore - hydraulic diffusivity, e)  solid - coefficient $\mathcal{C}$.}
    \label{Figure tau geom tau phys}
\end{figure}

Subsequently, we investigate potential relations between the geometrical tortuosity $\tau_{geom}^{phase}$, which serves as a morphometer, and the physical tortuosity $\tau_{phys}^ \Pi$, which is related to the sample property $\Pi$ normalized by its porosity.
These correlations are built based on the involved space: the pore for the hydraulic tortuosity, and the solid for the thermal and mechanical tortuosities.
The results are depicted in Figure \ref{Figure tau geom tau phys}.

\newpage 

\begin{figure}[pos=h]
    \centering
    \includegraphics[width=0.9\linewidth]{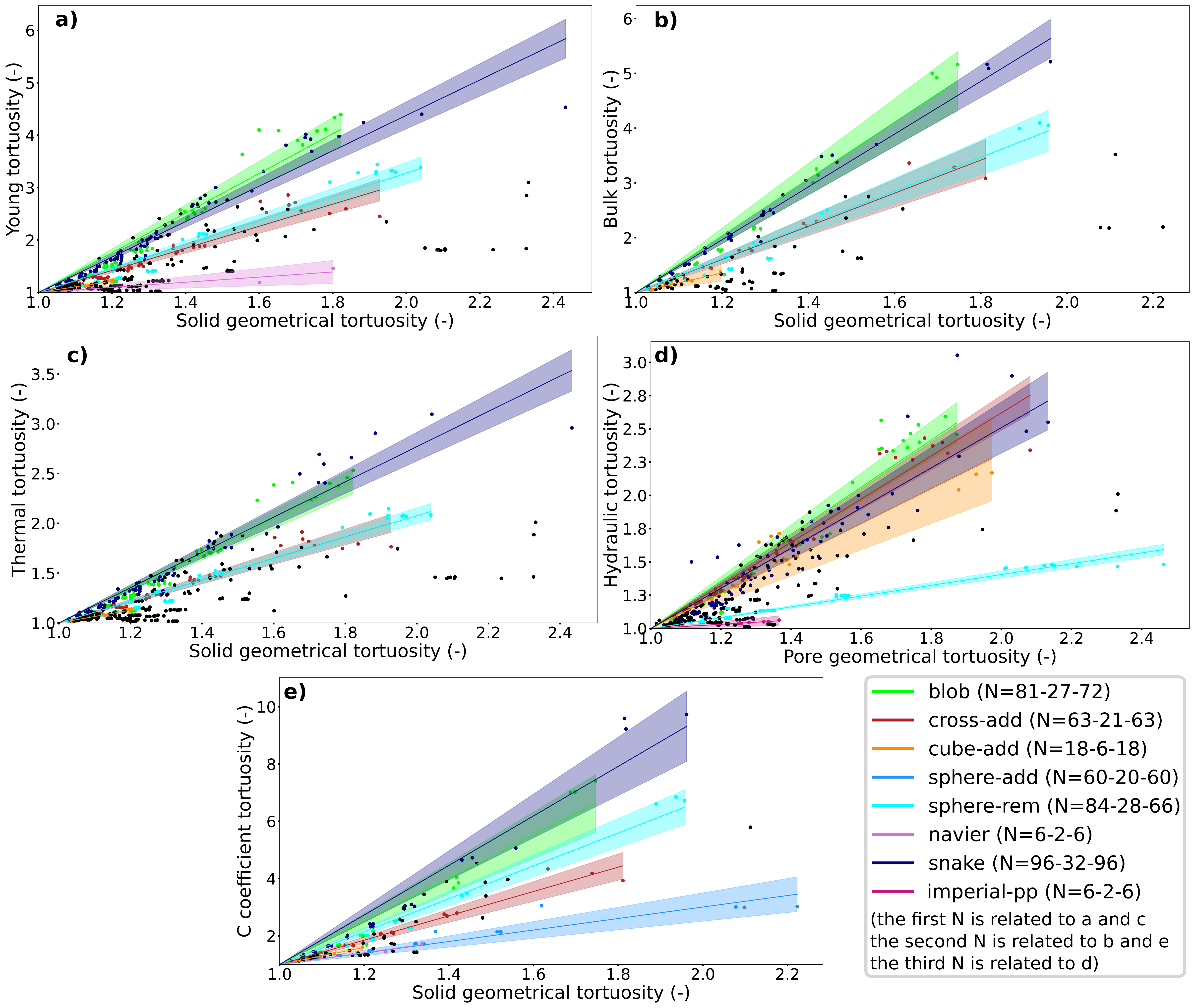}
    \caption{Fit between the geometrical tortuosity $\tau_{geom}^{phase}$ and the physical tortuosity $\tau_{phys}^\Pi$: a) solid - Young modulus, b) solid - bulk modulus, c) solid - thermal conductivity, d) pore - hydraulic diffusivity, and e) solid - coefficient $\mathcal{C}$.}
    \label{Figure tau geom tau phys fit}
\end{figure}

Correlations can only be observed if we group the microstructures according to their generation algorithms (Section \ref{SectionAlgorithm Generation}).
We use the expression $\tau_{phys}^\Pi=a_{algo}^\Pi\cdot\left(\tau_{geom}^{phase}-1\right)+1$, which fits well the simulation results.
The best-fit values of the coefficients $a_{algo}^\Pi$ were determined by a least square error method. 
From Figure \ref{Figure tau geom tau phys}, only the generation algorithms with a correlation coefficient $R^2$ larger than $0.85$ are retained and the results of the estimations of this fit are given in Table \ref{Table fit tau geom tau phys families} and illustrated in Figure \ref{Figure tau geom tau phys fit}.
The microstructures generated with the navier algorithm have been rejected. The number of microstructures $(<10)$ was too low to obtain a correlation.
The microstructures that are part of the CT-scan-based family were also discarded as the $R^2$ coefficients were low.
The last rejected microstructures were obtained with the algorithm sphere-add.
The $R^2$ coefficients were slightly smaller than the criterion ($\approx0.8$).

\begin{table}[pos=h]
    \centering
    \caption{Estimation of $a_{algo}^\Pi$ from the data available in Figure \ref{Figure tau geom tau phys fit}.}
    \begin{tabular}{|l|c|c|c|c|c|}
        \hline
        Generation algorithm & $a_{algo}^{Young}$ ($R2$) & $a_{algo}^{bulk}$ ($R2$) & $a_{algo}^{cond}$ ($R2$) & $a_{algo}^{diff}$ ($R2$) & $a_{algo}^{dila}$ ($R2$) \\
        \hline
        blob       & 3.79 (0.93) & 5.17 (0.96) & 1.73 (0.95) & 1.77 (0.94) & 7.53 (0.94) \\
        cross-add  & 2.11 (0.94) & 3.02 (0.96) & 1.08 (0.95) & 1.62 (0.96) & 4.25 (0.96) \\
        cube-add   & 1.08 (0.94) & 1.78 (0.94) & 0.642 (0.96) & 1.31 (0.87) & 2.98 (0.99)  \\
        sphere-rem & 2.28 (0.94) & 3.08 (0.96) & 1.08 (0.96) & 0.406 (0.97) & 5.74 (0.97) \\
        snake      & 3.38 (0.94) & 4.82 (0.98) & 1.77 (0.94) & 1.51 (0.88) & 8.65 (0.95) \\
        \hline
    \end{tabular}
    \label{Table fit tau geom tau phys families}
\end{table}

\subsection{Physical tortuosities of solid and pore spaces}
\label{Section phys phys tau}

\begin{figure}[pos=h]
    \centering
    \includegraphics[width=0.9\linewidth]{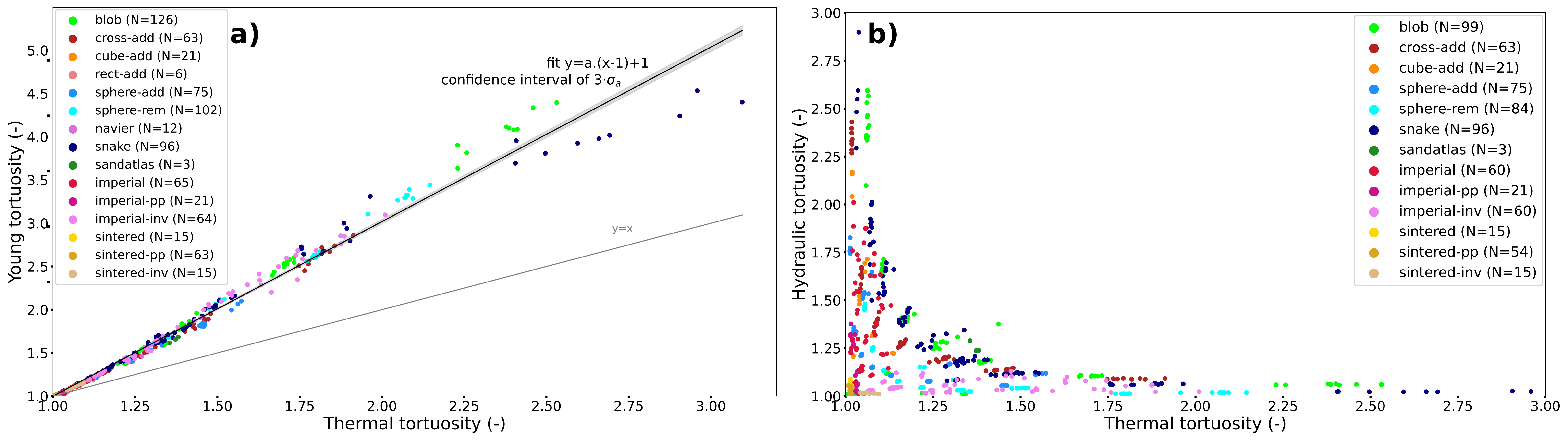}
    \caption{Correlation between the physical tortuosities $\tau_{phys}$ based on a) Young modulus - thermal conductivity and b) hydraulic diffusivity - thermal conductivity.}
    \label{Figure tau phys tau phys}
\end{figure}

Finally, the relation between the physical tortuosities is explored in Figure \ref{Figure tau phys tau phys}.

A strong correlation between the Young tortuosity $\tau_{phys}^{Young}$ and the thermal tortuosity $\tau_{phys}^{cond}$ appears in Figure \ref{Figure tau phys tau phys}a.
An expression $\tau_{phys}^{Young}=a^{E,\,\lambda }\cdot\left(\tau_{phys}^{cond}-1\right)+1$ has shown to represent a strong fit. 
The best-fit value of the coefficient $a^{E,\,\lambda }=2.02$ has been determined by a least square error method, inducing an accurate correlation coefficient $R^2=0.99$.

On the opposite, no clear correlation was found between the hydraulic tortuosity $\tau_{phys}^{hyd}$ and the thermal tortuosity $\tau_{phys}^{cond}$ which is depicted in Figure \ref{Figure tau phys tau phys}b.

\newpage


\section{Discussion}
\label{Section Discussion}

\subsection{What does geometrical tortuosity explain?}
\label{Section Geometry dictates Physics}

For a group of microstructures that have been generated with the same algorithm, the geometrical tortuosity is linearly correlated with the associated physical tortuosity (Figure \ref{Figure tau geom tau phys fit}).
Such correlations have been established in the literature for conductive transport, where geometrical tortuosity, combined with porosity and constrictivity, predicts the effective conductivity \cite{Gaiselmann2014,Stenzel2016,Stenzel2017,Neumann2020}. The present contribution extends this observation to the elastic stiffness of the solid phase.
However, the slope $a_{algo}^\Pi$ of the relation differs between morphometric algorithms (Table~\ref{Table fit tau geom tau phys families}, Figure \ref{Figure tau geom tau phys fit}), and the correlation is weak across algorithms of generation. The geometrical tortuosity therefore captures an important part of the microstructural control on the effective properties, but not all of it. Other descriptors, such as constrictivity \cite{Gaiselmann2014,Stenzel2016,Stenzel2017,Neumann2020} and the specific surface \cite{Lindqwister2025} are needed to obtain a generation algorithm-independent prediction.

The constrictivity, often defined as $\beta=\left(r_{min}/r_{max}\right)^2$ \cite{Petersen1958}, where $r_{min}$ and $r_{max}$ are characteristic bottleneck and bulge radii of the phase, quantifies the narrowings that lie in series along the transport path. The specific surface $S_v$ is related to the mean size of the phase, but it does not distinguish whether small features act as bottlenecks or as dead ends. 
From the statistical analysis made by \cite{Lindqwister2025, Gaiselmann2014,Stenzel2016,Stenzel2017,Neumann2020}, both descriptors therefore carry complementary information that is not captured by the geometrical tortuosity alone.

\vskip\baselineskip

To assess whether generation algorithm-independent morphological descriptors can predict the effective properties, a linear model based on the Minkowski functionals is fitted on the dataset, following  \cite{Guevel2022, Lindqwister2025, Zwarts2027}.
As a reminder, Hadwiger's theorem \cite{Armstrong2019, Klain1995} states that any motion-invariant, additive and continuous functional of a microstructure is a linear
combination of its four Minkowski functionals. Effective properties are not additive, so the theorem does not guarantee such a linear relation. It nevertheless motivates the use of these four functionals as a compact and complete set of integral-geometric descriptors.
These four Minkowski functionals are:
\begin{align}
    M_0 &= \frac{1}{V}\int_\Omega dV  \text{ , the porosity}\\
    M_1 &= \frac{1}{V}\int_{\partial\Omega} dS \text{ , the specific surface}\\
    M_2 &= \frac{1}{V}\int_{\partial\Omega} (1/r_1 + 1/r_2)\, dS \text{ , the normalized total mean curvature}\\
    M_3 &= \frac{1}{V} \int_{\partial\Omega} (1/r_1r_2)\, dS \text{ , the normalized total Gaussian curvature}
\end{align}
where $r_1$ and $r_2$ are the principal radii of curvature of the surface element $dS$.

\begin{figure}[pos=h]
    \centering
    \includegraphics[width=0.8\linewidth]{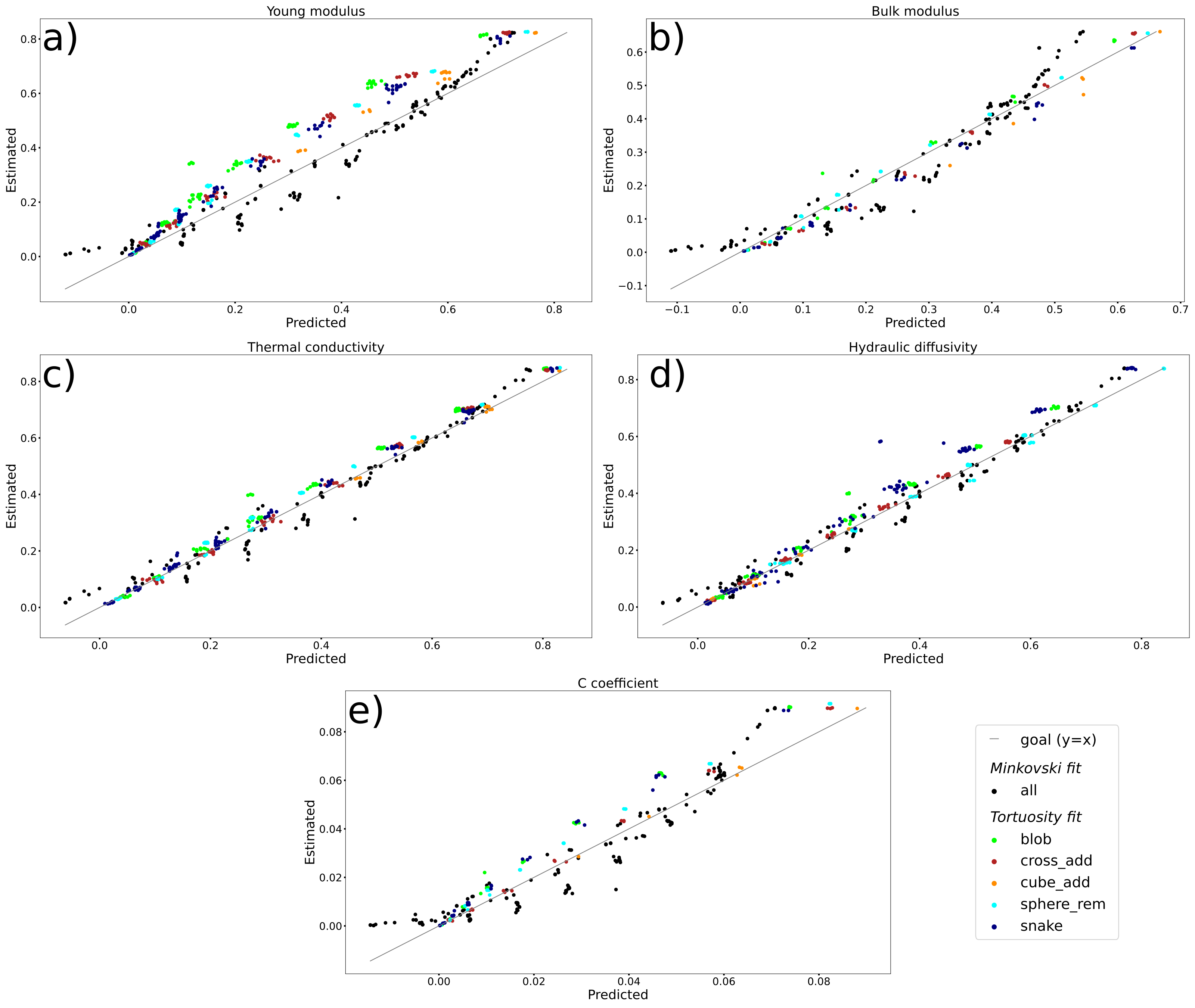}
    \caption{Evaluation of the Minkowski-based and tortuosities-based models' performance for the estimation of a) the Young modulus, b) the bulk modulus, c) the thermal conductivity, d) the hydraulic diffusivity, and e) the C coefficient.}
    \label{fig pred est mink tau}
\end{figure}

A relation $\Pi = a_0\cdot M_0 + a_1\cdot M_1 + a_2\cdot M_2 + a_3\cdot M_3 + \Pi_0$ is assumed and the coefficients $a_0$, $a_1$, $a_2$, $a_3$, and $\Pi_0$ are fitted with a least square error method. 
The results of the predictions based on the Minkowski approach are compared in Figure \ref{fig pred est mink tau} with the predictions based on the tortuosities.

The Minkowski-based prediction can be analyzed to determine the weight of each functional and estimate its individual importance in the estimation ($w_i=a_i\cdot\overline{M_i}$, with $\overline{M_i}$ the average morphometer value in the dataset). 
It appears in Table \ref{tab weight minkowski} that the dominant Minkowski functional is the porosity $(M_0)$, followed by the specific surface $(M_1)$.
The remaining morphometers (normalized total mean curvature and normalized total Gaussian curvature) have a minor effect on the prediction.

\begin{table}[pos=h]
    \centering
    \caption{Participation of the different Minkowski functionals in the sample properties.}
    \begin{tabular}{|l|c|c|c|c|}
        \hline
        Parameter & $w_0/w_0$ & $w_1/w_0$ & $w_2/w_0$ & $w_3/w_0$ \\
        \hline
        Young modulus & 1.000 & 0.100 & 0.016 & 0.003 \\
        Bulk modulus & 1.000 & 0.071 & 0.046 & 0.008 \\
        Thermal conductivity & 1.000 & 0.106 & 0.007 & 0.009 \\
        Hydraulic diffusivity & 1.000 & 0.069 & 0.012 & 0.002 \\
        C coefficient & 1.000 & 0.101 & 0.020 & 0.023 \\
        \hline
    \end{tabular}
    \label{tab weight minkowski}
\end{table}

Even if the Minkowski functionals can be employed, it is essential to remind that they can not integrate directionality.
These functionals have recently been extended to tensors in order to encode direction and anisotropy \cite{SchroderTurk2013, Khurana2026}.
However, the estimation remains more complex than the notion of tortuosity.
Moreover, our observation of strong morphological algorithm dependence indicates that geometrical tortuosity does not alone characterize the microstructure. Different morphologies may share similar tortuosities while exhibiting distinct connectivity or bottleneck patterns.
Future development should extend the notion of tortuosity to include second-order approximation in order to increase the quality of the prediction.

\newpage

\subsection{Interplay between pore and solid spaces}

As illustrated in Figure \ref{Figure tau geom tau geom}, the interplay between the tortuosities of the two phases shows that a tortuous pore space implies a non-tortuous solid space (and vice versa).
This observation restricts the estimation of one from the other to a limited definition domain $\left(\approx [1.1,\;1.3]\right)$. 
Outside this range, the estimation is ill-conditioned.


The same qualitative trade-off is observed between the physical tortuosities of the two phases (Figure~\ref{Figure Summary Correlations}), for instance between the pore-phase tortuosity $\tau_{phys}^{diff}$ and the solid-phase tortuosities $\tau_{phys}^{cond}$, $\tau_{phys}^{bulk}$ and $\tau_{phys}^{Young}$, as well as between the geometrical tortuosity of one phase and the physical tortuosity of the complementary phase. 

However, the relation fitted on the geometrical tortuosities (Section~\ref{Section geom geom tau}) does not apply to these pairs. 
To understand this difference, established relations in Sections \ref{Section geom geom tau} 
and \ref{Section geom phys tau} $\left(\tau_{phys}^{\Pi}= a^\Pi_{algo}\cdot\left(\tau_{geom}^{phase}-1\right)+1\right)$ are combined:
\begin{align}
    \tau_{phys}^{diff}&= a^{diff}_{algo}\cdot\left(\frac{C}{\tau_{geom}^{solid}-1}\right)+1
    \label{Eq tau phys diff tau geom solid}\\
    \tau_{phys}^{\Pi,\, solid}&= a^{\Pi,\,solid}_{algo}\cdot\left(\frac{C}{\tau_{geom}^{pore}-1}\right)+1\text{, with }\Pi,\, solid=cond\text{, }bulk\text{, }Young\text{, or }dila
    \label{Eq tau phys solid tau geom pore}
\end{align}

The generation algorithm dependency of the slope, discussed in further detail in Section \ref{Section Geometry dictates Physics}, induces a morphological algorithm dependency in the potential correlation between the geometrical tortuosity of a given phase and the physical tortuosity that activates the complementary phase, see Equations \ref{Eq tau phys diff tau geom solid} and \ref{Eq tau phys solid tau geom pore}.
This aspect renders a correlation based on the entire dataset between these tortuosities impossible.

Going further, the established relations in Section \ref{Section geom phys tau} can be injected into Equation \ref{Eq tau phys solid tau geom pore} to relate the physical tortuosities that activate the complementary spaces:

\begin{equation}
    \tau_{phys}^{\Pi,\, solid}= a^{\Pi,\,solid}_{algo}\cdot a^{diff}_{algo}\cdot\left(\frac{C}{\tau_{phys}^{diff}-1}\right)+1
    \label{Eq tau phys solid tau phys diff}
\end{equation}

Similarly to previous observations, a strong generation algorithm dependency appears by applying the numerical values of $a^{\Pi,\,solid}_{algo}$ and $a^{diff}_{algo}$ (available in Table \ref{Table fit tau geom tau phys families}) to estimate the product obtained in Equation \ref{Eq tau phys solid tau phys diff}.
For instance, the factor $a^{Young}_{algo}\cdot a^{diff}_{algo}$ is in the range $\left[1.3-9.2\right]$, the factor $a^{bulk}_{algo}\cdot a^{diff}_{algo}$ in $\left[0.9-5.1\right]$, the factor $a^{cond}_{algo}\cdot a^{diff}_{algo}$ in $\left[0.4-3.1\right]$, and the factor $a^{dila}_{algo}\cdot a^{diff}_{algo}$ in $\left[2.3-13.1\right]$. 
Thus, the morphological algorithm dependency still exists for the correlation between the physical tortuosities that activated distinct phases.

\vskip\baselineskip

The pore and solid spaces appear strongly related as they are complementary.
However, estimating one from the other is limited to a narrow range (for geometrical tortuosities) or impossible (if at least one physical tortuosity is considered). 

\subsection{Why are thermal and mechanical tortuosities correlated?}

Physics-based tortuosities are classically defined for transport properties \cite{Holzer2023}. Applying the same normalization to elastic moduli (Equation \eqref{Eq tau phys solid}) amounts to comparing the effective modulus with its Voigt bound. Related ideas appear in the porous-ceramics literature \cite{wagh_open_1991,pabst_critical_2015} and in cross-property relations between conductivity and elasticity \cite{kachanov_explicit_2001,gibiansky_rigorous_1998}. The present work uses this common normalization to compare transport and mechanical tortuosities systematically with geometrical ones on a large set of digital microstructures, and to identify the range of validity of the thermal–mechanical correlation.

In particular, Figure \ref{Figure tau phys tau phys}a depicts that the mechanical tortuosity is proportional to the thermal tortuosity, across all algorithms of generation. This confirms prior observations \cite{Zamora1993,Gegenhuber2012,Pimienta2014}.

\begin{figure}[pos=h]
    \centering
    \includegraphics[width=0.9\linewidth]{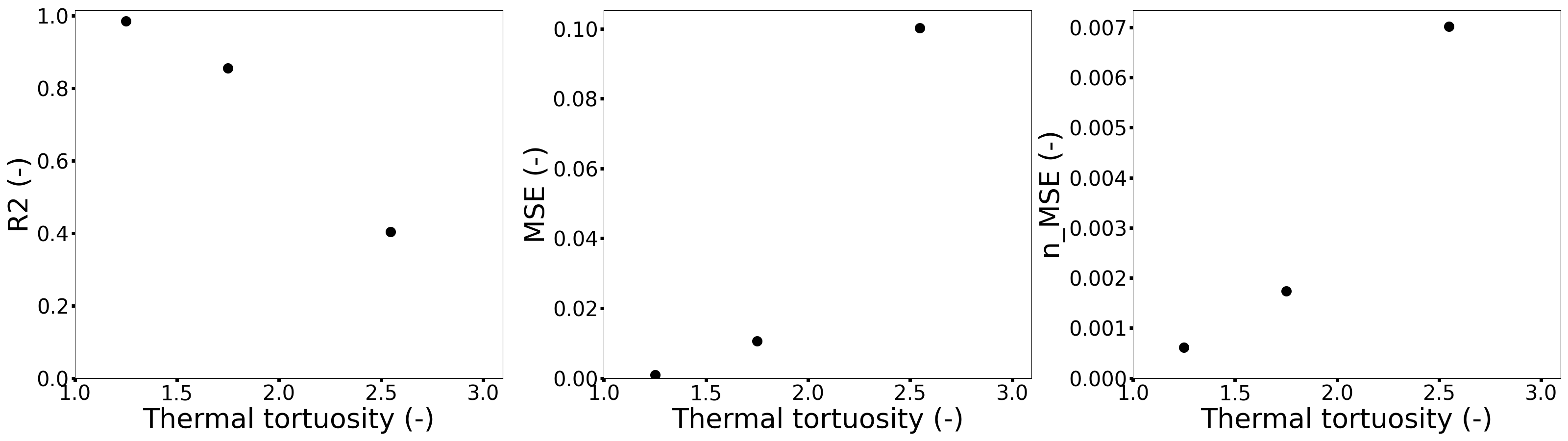}
    \caption{The quality ($R2$, mean square error, and normalized mean square error) of the relation $\tau_{phys}^{Young}\left(\tau_{phys}^{cond}\right)$ decreases with the thermal tortuosity $\tau_{phys}^{cond}$.}
    \label{Figure tau phys MSE}
\end{figure}

To investigate more closely the validity range of this correlation, in Figure \ref{Figure tau phys tau phys}a, we divide the data into three subdomains $\left(\tau_{phys}^{cond}<1.5,\; 1.5<\tau_{phys}^{cond}<2,\; 2<\tau_{phys}^{cond}\right)$.
Subsequently, the correlation function $R2$, the mean square error MSE, and the normalized mean square error n\_MSE (the normalization is conducted considering the mean value of the prediction in the subdomain) are estimated for each subdomain.
These quality indicators show a good alignment for weakly tortuous geometries ($\tau_{phys}^{cond}<1.5$), but decrease with increasing thermal tortuosity (Fig.~\ref{Figure tau phys MSE}).

The significant correlation for low tortuosity can be interpreted by the fact that conductivity and stiffness are both controlled by the connected solid phase. Any increase in the tortuous character of the load-bearing skeleton increases the path length followed by both thermal fluxes and force chains.

\subsection{Why does the correlation between thermal and mechanical tortuosities break down?}
\label{Section T M mechanisms}

\subsubsection{Decorrelation of the thermal and mechanical tortuosities}

To better understand the divergence of the thermal and the mechanical mechanisms, we compare the underlying constitutive equations in \ref{Section derivation TM mechanisms}.
The governing equations may appear similar for small tortuosity, following the shape $C\frac{\partial^2 V}{\partial x^2}+C\frac{\partial^2 V}{\partial y^2}+C\frac{\partial^2 V}{\partial z^2}=0$, with $C$ is the thermal conductivity $\lambda$ or related to the Lamé coefficients $2\mu+l$, and $V$ is the temperature increment $\theta$ or the coordinates of the deformation $v_x$, $v_y$, or $v_z$.
However, the equations differ for strong tortuosity, see the derivations in \ref{Section derivation TM mechanisms}.
For weakly tortuous microstructures, both transport and load transfer remain dominated by the same connected solid path. The thermal and mechanical fields are therefore similarly organized, producing a near-linear relation between the associated physical tortuosities. As tortuosity increases, thermal transport continues to depend primarily on conductive-path connectivity, whereas mechanical load transfer progressively involves stress redirection, rotation of principal directions, and increasing deviatoric deformation. The two mechanisms therefore become less spatially aligned.

\subsubsection{Decorrelation of the thermal and mechanical fields}

To further analyze this variation between the two mechanisms, additional investigations are conducted on four selected samples from our database, based on CT-images (Table \ref{tab samples characteristics}).
These samples have been chosen as they correspond to real rock structures and low tortuosity range $\tau^{solid}_ {geom}<1.5$.

\begin{table}[pos=h]
    \caption{Geometrical characteristics of the samples investigated. The sample 1-X is obtained by inversion of the sample X.}
    \centering
    \begin{tabular}{|l||c||c|c|c|}
        \hline
        name & porosity (-) & $\tau_{geom,\,x}^{solid}$ & $\tau_{geom,\,y}^{solid}$  & $\tau_{geom,\,z}^{solid}$ \\
        \hline
        A & 0.21 & 1.078 & 1.070  & 1.068 \\
        B & 0.41 & 1.288 & 1.323  & 1.362 \\
        1-B & 0.59 & 1.204 & 1.162 & 1.174 \\
        1-A & 0.79 & 1.513 & 1.432 & 1.453 \\
        \hline
    \end{tabular}
    \label{tab samples characteristics}
\end{table}

\begin{figure}[pos=h]
    \centering
    \includegraphics[width=0.7\linewidth]{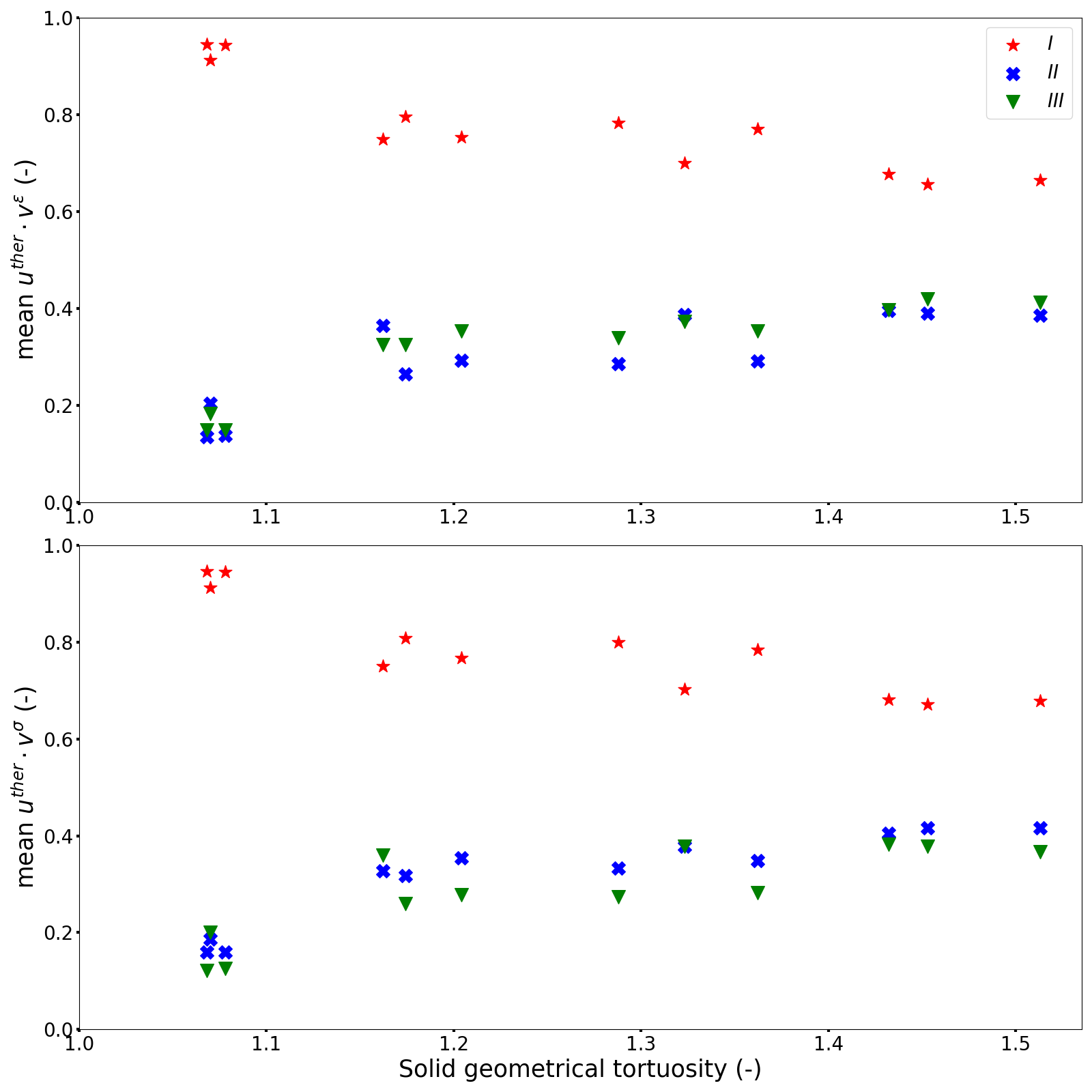}
    \caption{Evolution of the scalar product between the principal directions of the a) strain and b) stress tensors and the direction of the thermal flux.}
    \label{Figure tau solid dot ther mec}
\end{figure}

We estimate the relative orientation of the principal directions of the strain and stress tensors $v^\tau$ compared to the direction of the thermal flux $u^{ther}$, obtained from the oedometer tests (Section \ref{Section Young}) and the thermal field during the thermal diffusion tests (Section \ref{Section Diffusion}). This is done through Algorithm \ref{Algo Directions Tensor Flux}, available in \ref{Section Algorithms}.
The resulting products for the three main directions I, II, and III are depicted in Figure \ref{Figure tau solid dot ther mec}.

Figure \ref{Figure tau solid dot ther mec} shows that the major principal stress and strain directions gradually rotate away from the thermal flux direction as geometrical tortuosity increases. 
In particular, the major principal direction ($I$) rotates, from forming an angle of $18^\circ\;(u^{ther}\cdot v^{\boldsymbol{\tau}}_{I}\approx 0.95 \approx \text{cos}(18^\circ))$ with the direction of the thermal flux to an angle close to $53^\circ\;(u^{ther}\cdot v^{\boldsymbol{\tau}}_{I}\approx 0.6 \approx \text{cos}(53^\circ))$.
This indicates that mechanical load transfer no longer follows the dominant conductive pathway. The mechanical response increasingly relies on stress redistribution across multiple branches of the solid skeleton.

\begin{figure}[pos=h]
    \centering
    \includegraphics[width=0.7\linewidth]{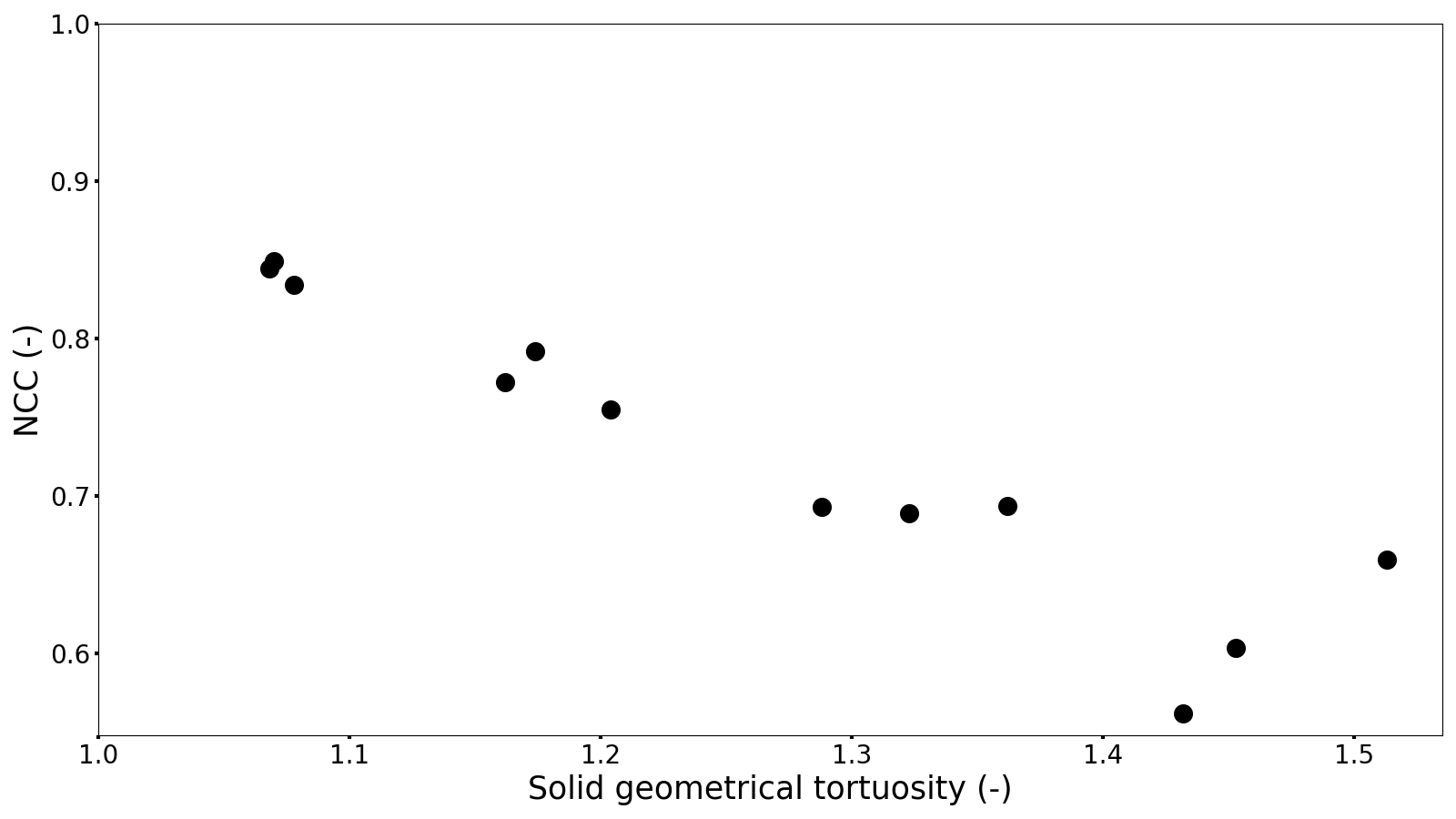}
    \caption{Evolution of the normalized cross-correlation coefficient \textit{NCC} with the geometrical tortuosity of the solid $\tau^{solid}_{geom}$ considering the mechanical and thermal energy fields.}
    \label{Figure tau solid NCC}
\end{figure}

An additional comparison of these fields can be conducted through the fields of energy.
The second law of thermodynamics describes the mechanical energy $\mathcal{E}^{mec}= 0.5\times \boldsymbol{\sigma}:\boldsymbol{\epsilon}$ and the thermal energy $\mathcal{E}^{ther}= -\frac{\boldsymbol{q^\theta}\cdot\boldsymbol{\nabla}\theta}{\theta}$ \cite{Coussy2004}.
Once these energy fields are computed in the entire domain, they are normalized by their mean values. 
The correlation between these two fields is explored through the normalized cross-correlation coefficient \textit{NCC} defined in Equation \ref{Eq NCC}. 
This coefficient is equal to $1$ for correlated fields and to $0$ for non-correlated fields.
The results obtained are depicted in Figure \ref{Figure tau solid NCC}.

\begin{equation}
    \textit{NCC}\left(\mathcal{E}^{mec},\:\mathcal{E}^{ther}\right) = 
    \frac{\sum\limits_{x,y,z}\mathcal{E}^{mec}(x,y,z)\times \mathcal{E}^{ther}(x,y,z)}{\sqrt{\sum\limits_{x,y,z}\mathcal{E}^{mec}(x,y,z)^2\;\sum\limits_{x,y,z}\mathcal{E}^{ther}(x,y,z)^2}}
    \label{Eq NCC}
\end{equation}

The correlation between the spatial distributions of the mechanical and thermal energy fields decreases with the geometrical tortuosity of the solid phase, 
demonstrating that thermal diffusion and mechanical energy storage occur in increasingly different regions of the solid phase. Consequently, when highly tortuous microstructures are considered, thermal conductivity no longer provides a complete proxy for the mechanical stiffness.

\newpage

\subsubsection{Analysis of extreme tortuosities}

\begin{figure}[pos=h]
    \centering
    \includegraphics[width=0.7\linewidth]{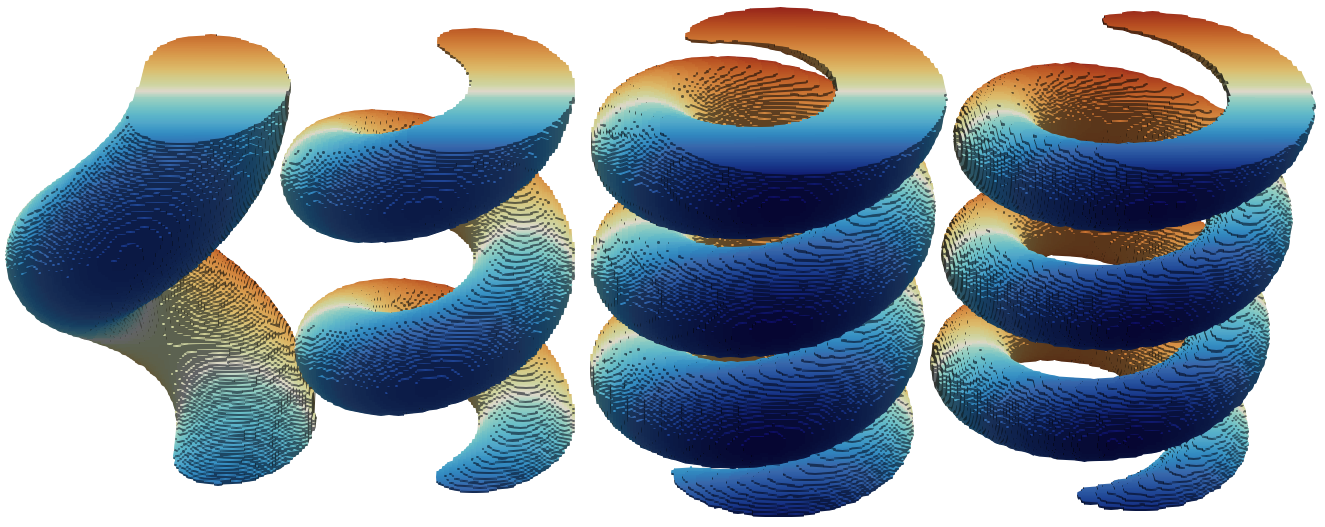}
    \caption{Selection of the spiral-shaped microstructures investigated.}
    \label{Figure spiral}
\end{figure}

A complementary investigation is conducted on a particular microstructure to achieve an extreme value of tortuosity, see Figure \ref{Figure spiral}. This is obtained with the solid spiral from the theoretical geometry family described in Section \ref{Subsection theoretical family}.

\begin{figure}[pos=h]
    \centering
    \includegraphics[width=0.8\linewidth]{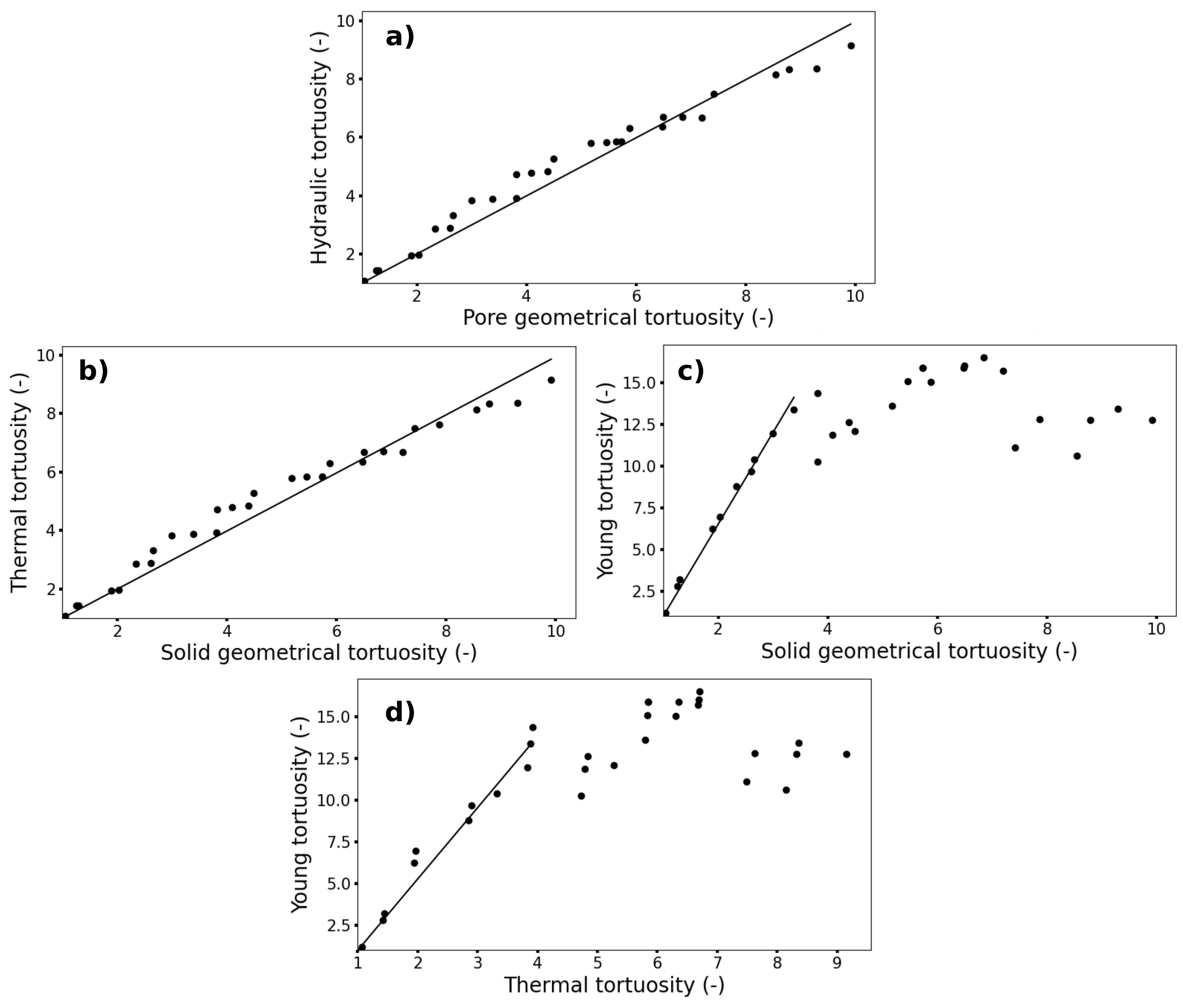}
    \caption{Focus on the spiral-based microstructures for the correlation between the tortuosities: a) $\tau_{geom}^{pore}-\tau_{phys}^{hyd}$, b) $\tau_{geom}^{solid}-\tau_{phys}^{cond}$, c) $\tau_{geom}^{solid}-\tau_{phys}^{Young}$, and d) $\tau_{phys}^{cond}-\tau_{phys}^{Young}$.}
    \label{Figure spiral taus}
\end{figure}

The computed geometrical and physical tortuosities obtained with these spiral-based microstructures are depicted in Figure \ref{Figure spiral taus}.
Figs. \ref{Figure spiral taus}a and b confirm the proportional relation between the geometrical tortuosity and the physical tortuosity, see Section \ref{Section geom phys tau}, for the mechanisms that are diffusive (hydraulic diffusivity and thermal conductivity).
However, both Figs. \ref{Figure spiral taus}c and d illustrate the divergence of the Young tortuosity $\tau_{phys}^{Young}$ from the proportional relations fitted at low tortuosity (Section \ref{Section geom phys tau}).

\begin{figure}[pos=h]
    \centering
    \includegraphics[width=0.7\linewidth]{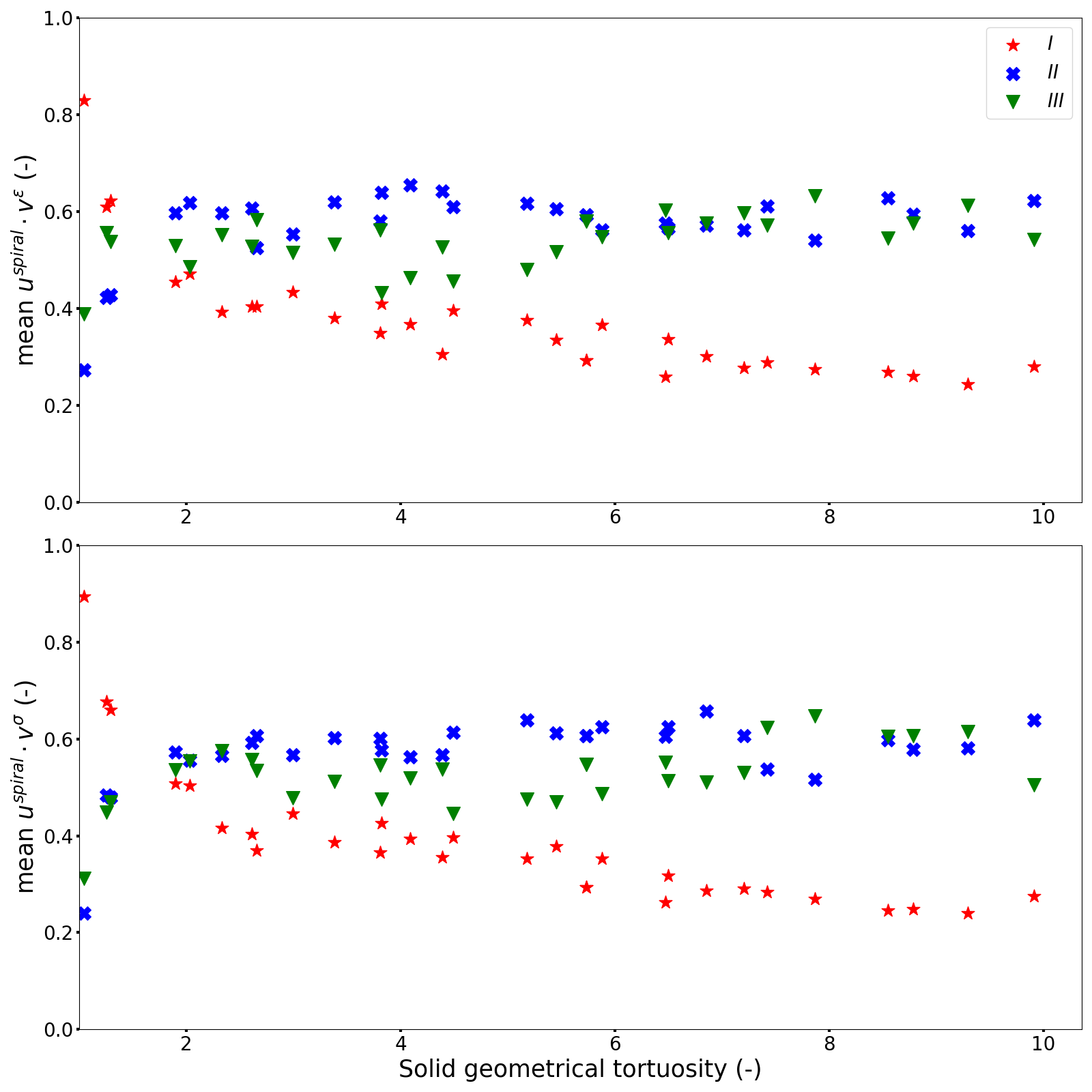}
    \caption{Evolution of the principal directions of the a) strain and b) stress tensors compared to the directrix of the spiral.}
    \label{Figure dot uv}
\end{figure}

In the following, a focus is made on the mechanisms involved during the mechanical oedometer tests.
The understanding of the divergence between the mechanical tortuosity $\tau_{phys}^{Young}$ and the geometrical tortuosity $\tau_{geom}^{solid}$ is based on the principal directions of the strains and stresses in the solid phase. 
To investigate this point, the Algorithm \ref{Algo Directions Tensor}, available in \ref{Section Algorithms}, is applied to the strain $\boldsymbol{\epsilon}$ and stress tensors $\boldsymbol{\sigma}$ obtained with the microstructures investigated.
The results of this Algorithm are depicted in Figure \ref{Figure dot uv}, and it appears that the directions of the principal directions evolve with the geometrical tortuosity of the solid phase $\tau_{geom}^{solid}$.
In particular, it appears that the major principal direction ($I$) rotates, from forming an angle of $30^\circ\;(u^{spiral}\cdot v^{\boldsymbol{\tau}}_{I}\approx 0.85\approx \text{cos}(30^\circ))$ with the directrix of the spiral to an angle close to $80^\circ\;(u^{spiral}\cdot v^{\boldsymbol{\tau}}_{I}\approx 0.17\approx \text{cos}(80^\circ))$.

\begin{figure}[pos=h]
    \centering
    \includegraphics[width=0.7\linewidth]{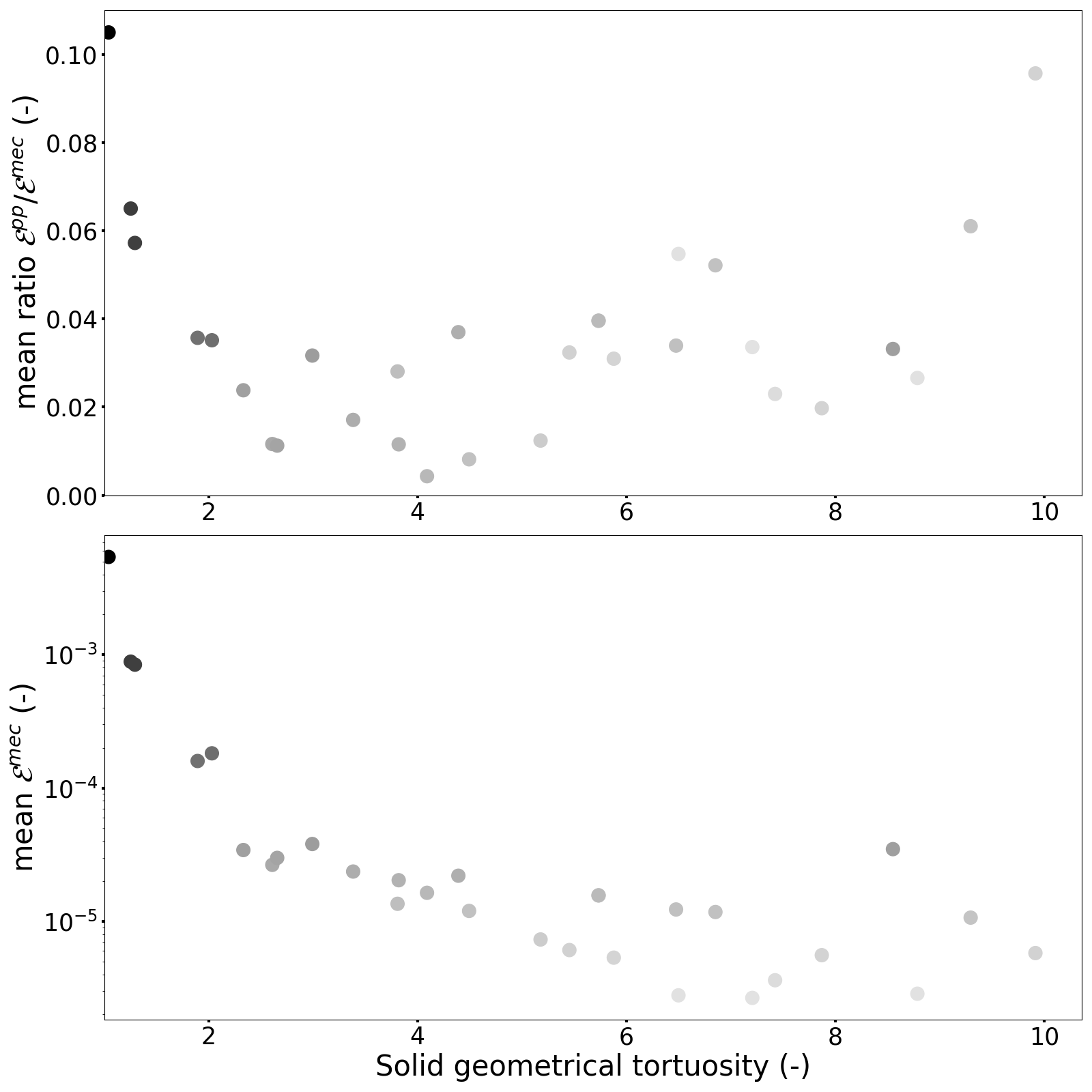}
    \caption{Evolution of a) the nature distribution of the mechanical solicitation and of b) the total mechanical energy (the dots are colored following the value of $\log\left(\mathcal{E}^{mec}\right)$), greater values corresponding to darker dots.}
    \label{Figure f Evol Etot}
\end{figure}

This rotation of the principal directions comes with a variation of the nature of the mechanical loading transmitted in the solid phase of the microstructure.
As shown in Equation \ref{Eq Energies Nature}, the total mechanical energy $\mathcal{E}^{mec}$ in the microstructure can be divided into a volumetric mechanical energy $\mathcal{E}^{pp}$, a deviatoric mechanical energy $\mathcal{E}^{dd}$, and cross-term mechanical energies $\mathcal{E}^{pd}/\mathcal{E}^{dp}$.
Subsequently, Algorithm \ref{Algo Energies Nature}, available in \ref{Section Algorithms}, is applied to determine the distribution of the natures of the mechanical energy for an investigated microstructure, and Figure \ref{Figure f Evol Etot} depicts the results obtained.

\begin{align}
    \mathcal{E}^{mec} &= 0.5\times\boldsymbol{\sigma}:\boldsymbol{\epsilon} =
    0.5\times\left(\boldsymbol{\sigma^p}+\boldsymbol{\sigma^d}\right):\left(\boldsymbol{\epsilon^p}+\boldsymbol{\epsilon^d}\right)\nonumber\\
    &= 0.5\times\left[\boldsymbol{\sigma^p}:\boldsymbol{\epsilon^p}+\boldsymbol{\sigma^p}:\boldsymbol{\epsilon^d}+\boldsymbol{\sigma^d}:\boldsymbol{\epsilon^p}+\boldsymbol{\sigma^d}:\boldsymbol{\epsilon^d}\right]\nonumber\\
    &= \mathcal{E}^{pp}+ \mathcal{E}^{pd}+ \mathcal{E}^{dp}+ \mathcal{E}^{dd}
    \label{Eq Energies Nature}
\end{align}
where $\boldsymbol{\tau^p}$ is the volumetric part and $\boldsymbol{\tau^d}$ is the deviatoric part of the tensor, verifying $\boldsymbol{\tau}=\boldsymbol{\tau^p}+\boldsymbol{\tau^d}$ and $\boldsymbol{\tau^p}=I_1/3 \cdot\pmb{\mathcal{I}}$, with $I_1=\text{trace}(\boldsymbol{\tau})$.
It is worth noting that the cross-term mechanical energies $\mathcal{E}^{pd}$ and $\mathcal{E}^{dp}$ are approximately null.

\newpage

Figure \ref{Figure f Evol Etot}a illustrates the evolution of the type of mechanical solicitation, emphasizing a decrease in the importance of the volumetric energy with the geometrical tortuosity of the solid phase.
It is worth noting that an increase of this term appears for large values of the tortuosity.
However, this phenomenon remains an artifact, due to the decrease by several orders of magnitude of the total energy, see Figure \ref{Figure f Evol Etot}b.
This reduction of the order of magnitude introduces numerical issues.

Thermal diffusion has no equivalent of the decomposition from volumetric to deviatoric parts in mechanical behavior. Consequently, once the mechanical response becomes increasingly controlled by deviatoric deformation, no direct correspondence with thermal conduction can be expected.

For low tortuosity, the solid skeleton is only weakly perturbed from a straight load-bearing network. Thermal fluxes and stresses therefore follow similar trajectories through the microstructure, explaining the near-linear relation observed under low tortuosity. As tortuosity increases, stress concentrations develop around bends, branches and local bottlenecks, amplified in the spiral structure with extreme mechanical tortuosity. The associated stress redistribution induces shear-dominated deformation modes that reduce stiffness more strongly than conductivity. The thermal tortuosity therefore continues to increase approximately proportionally to the geometrical tortuosity, whereas the mechanical tortuosity departs from this trend.

Moreover, part of the divergence between thermal and mechanical tortuosities may stem from the increasing anisotropy of the connected solid network. Heat transport is controlled by the conductivity projected along the macroscopic gradient, whereas elasticity depends on the full tensorial stiffness response. Increasing anisotropy therefore would increase the distinction between the two mechanisms.

\newpage 

\subsection{Implications for rock characterization}

The correlation between mechanical and thermal tortuosities is of practical interest for the characterization of underground reservoirs.
It may remain difficult to core intact rock material at the dimensions required for the mechanical tests \cite{Dudley2016}, while the determination of the thermal properties can be conducted with rock fragments \cite{Popov2016}.
Thermal conductivity measurement can then enable a first estimate of the effective mechanical stiffness, using the estimated porosity and the established correlation. 
This estimation remains subject to the limits of the framework we presented herein.
Indeed, the FFT formulation is unable to integrate the cracks that exist in the damaged rock. 
Moreover, our model also assumes perfectly insulating pores for heat transfer, so it applies only for dry rock.

In this context, the determination of the reference property $\Pi^{phase}$, see Equations \ref{Eq tau phys pore} and \ref{Eq tau phys solid}, becomes essential.
For a monomineralic rock, such as pure limestone or sandstone composed only of quartz, the intrinsic parameter of the mineral should be employed as a reference.  
For a composite material, this reference value can be more difficult to determine and requires a homogenization step. 
The reference is the property of an equivalent solid, determined from the distribution and the volume fractions of the minerals.

Facing the need for advanced visualization and computational resources, a more accessible alternative method can be conducted by considering relative characterization.
As the property of the reference $\Pi^{phase}$ is unknown in this case, an effective physics-based tortuosity $t^\Pi_{phys}$ for solid mechanisms is used instead, see its definition in Equation \ref{Eq rel tau phys solid}.

\begin{equation}
    t^\Pi_{phys} = \sqrt{\frac{1-\phi}{\Pi^{eff}}}
    \label{Eq rel tau phys solid}
\end{equation}

The correlation established between the thermal and the mechanical tortuosities, see Figure \ref{Figure tau phys tau phys}a, remains linear for these effective tortuosities. However, its slope and intercept depend on the unknown solid properties and must be calibrated for each rock type. 
To do so, one should measure the effective thermal conductivity and mechanical stiffness for several samples.
Once the slope of the correlation is determined and some reference parameters are estimated, the mechanical stiffness can be estimated from the evaluation of the thermal performance of the material in the same way as discussed below.

For instance, this can provide a first estimate of the stiffness from the measured conductivity and porosity:
\begin{equation}
  E_{eff} \approx \frac{(1-\phi)\,E_{s}}{\left[1 + a^{E,\lambda}\left(\sqrt{\lambda_{s}(1-\phi)/\lambda_{eff}} - 1\right)\right]^{2}}.
\end{equation}

To the authors knowledge, no experimental dataset combines thermal conductivity, stiffness, and image-based tortuosities for the same samples, so a direct validation is not possible here.
However, the correlation between the thermal and mechanical mechanisms has already been explored in the literature with experimental data leading to an empirical relationship \cite{Zamora1993} and with a statistical approach \cite{Gegenhuber2012}. 
Later, \emph{Pimienta et al.} have established a framework based on Mori-Tanaka homogenization schemes to predict the rocks thermal conductivity from elastic wave velocities, mineralogy, and microstructure \cite{Pimienta2014}.
In particular, the authors established relations for the thermal conductivity $\lambda^{Pimienta}$ and the elastic mechanical parameters $K^{Pimienta}$ and $G^{Pimienta}$ for three models of rock: composed of pores, composed of microcracks, and composed of pores and microcracks.
In the following, we compare our results against the model of \emph{Pimienta et al.}. We only focus on the porous rock model without cracks, described in Eq. \ref{Eq Pimienta Porous Rock} as it is representative of the microstructures investigated in this paper.

\begin{align}
    \begin{cases}
         \lambda^{phase}/\lambda^{Pimienta} &= 1 + \frac{3\,\phi}{2\,(1-\phi)}\\
        K^{phase}/K^{Pimienta} &= 1 + \frac{3}{2}\frac{\phi\,\left(1-\nu^{phase}\right)}{(1-\phi)\left(1-2\,\nu^{phase}\right)}  
        \\
        G^{phase}/G^{Pimienta} &=  1 + \frac{15}{7}\frac{\phi\,\left(1-\nu^{phase}\right)}{(1-\phi)\left(7-5\,\nu^{phase}\right)}
    \end{cases} \label{Eq Pimienta Porous Rock}
\end{align}

where $\Pi^{phase}$ is the intrinsic parameter of the solid phase, $\Pi^{Pimienta}$ is the property at the sample scale, and $\phi$ is the porosity.

Using the definition of the tortuosity from Eq. \ref{Eq tau phys solid} and the relation between the elastic mechanical properties $\left(E = \frac{9\cdot K\cdot G}{3\cdot K+G}\right)$, the correlation between the thermal and mechanical tortuosities can be investigated.

For low porosity, the porous-rock model of \cite{Pimienta2014} predicts a linear relation between the thermal and Young tortuosities with a slope close to 2.
This agrees with our FFT-based coefficient $a^{E,\lambda} = 2.02$. In the dilute limit, the slope reduces to $(c_E-1)/(c_\lambda-1)$, where $c_\lambda = 3/2$ and $c_E \approx 2$ are the dilute coefficients for spherical pores, and it depends only weakly on $\nu_s$. 
The correlation in Section \ref{Section phys phys tau} is therefore consistent with classical micromechanics for weakly tortuous microstructures. However, this model \cite{Pimienta2014} assumes isolated spherical pores and covers only thermal tortuosity $\lesssim 1.2$. It cannot capture the reduced correlation that we demonstrate for tortuous solid networks (Figures. \ref{Figure tau phys MSE} and \ref{Figure spiral taus}), where the load transfer is no longer dominated by volumetric deformation. 

A similar divergence between processes acting in the same phase has been observed for other pairs of properties. 
In the pore phase, the electrical tortuosity is linearly related to the hydraulic tortuosity, until a certain tortuosity level, beyond which the hydraulic tortuosity increases faster due to the growing influence of the pore walls through the no-slip condition \cite{Zhu2026}. Note that this hydraulic effect is not captured by the pore-phase conduction model used in the present work.



\newpage
\section{Conclusion}

We present a Digital Rock Physics database of synthetic and real CT-based microstructures, together with their predicted mechanical and multiphysics transport properties, obtained with a FFT solver.
Possible correlations between the geometrical and various physical tortuosities are analyzed.
For this contribution, the classical definition of the physical tortuosity is extended by the mechanical and multiphysics coupled behaviors.

Geometrical tortuosity captures an important component of the microstructural control on transport and mechanical behavior, but it is not a universal descriptor. Microstructures exhibiting similar tortuosity may display different physical responses because connectivity, constrictivity, surface geometry, and phase organization also influence effective properties.

Despite the morphological algorithm dependence observed for individual geometrical descriptors, thermal and mechanical tortuosities exhibit a remarkably strong correlation across the investigated microstructures. This confirms prior empirical and theoretical observations \cite{Zamora1993,Gegenhuber2012,Pimienta2014} 
and suggests that both transport and load transfer are mainly controlled by the same connected solid path within the material.

The correlation however weakens for highly tortuous structures. Field analysis reveals that thermal transport and mechanical load transfer progressively organize differently within the solid network. While thermal conduction remains governed by a scalar diffusion process, elasticity increasingly involves stress redistribution, principal-direction rotation, and deviatoric deformation. These mechanisms explain the divergence between thermal and mechanical tortuosities observed at large tortuosity.

These findings suggest that thermal measurements may provide useful indirect information on the mechanical organization of porous materials when both processes are governed by the same connected solid phase. More broadly, the results clarify the conditions under which tortuosity-based descriptors can serve as bridges between transport and mechanical behavior, while also identifying the limitations of such approaches in highly tortuous materials.


\vskip\baselineskip

Our study remains limited to the geodesic tortuosity as a selected morphometer, and may be expanded to additional descriptors in the future.
Various methods can be employed to estimate similar morphometers \cite{Holzer2023}.
For instance, the M-tortuosity \cite{Chaniot2019, Chaniot2024}, estimated on the tortuosities between random points in the microstructure, or the H-tortuosity \cite{Chaniot2020}, which quantifies the local variation of the tortuosity, could be employed to gain further insights on morphology controls on the performances at the sample scale.

\vskip\baselineskip

It is fundamental to specify that the correlations established by the presented investigations should be challenged by experimental campaigns. 
Even if the artificial microstructures investigated herein remain representative, they do not consider features such as heterogeneous minerals, the presence of unresolved sub-resolution cracks and discontinuities, or the influence of additional physics, such as the thermal radiation at the pore scale, for instance.
The use of mostly pure samples, similar to sandstone, or of artificial rock analogs, made of sintered glass beads \cite{Carbillet2021}, for example, could favor this experimental validation.


\section*{Acknowledgements}

This research has been partially funded by the French National Research Agency (Grant ANR‐22‐CPJ1‐0027‐01).
The present work is developed within the framework of the REFROZEN ANR-DFG project with the Aachen University of Technology (RWTH) in Germany.


\appendix

\renewcommand{\thesection}{Appendix \Alph{section}}

\renewcommand{\thesubsection}{\Alph{section}.\arabic{subsection}}


\section{A diffuse interface to reduce the high-frequency artifacts}
\label{Section interface width}

\begin{figure}[pos=h]
    \centering
    \includegraphics[width=0.95\linewidth]{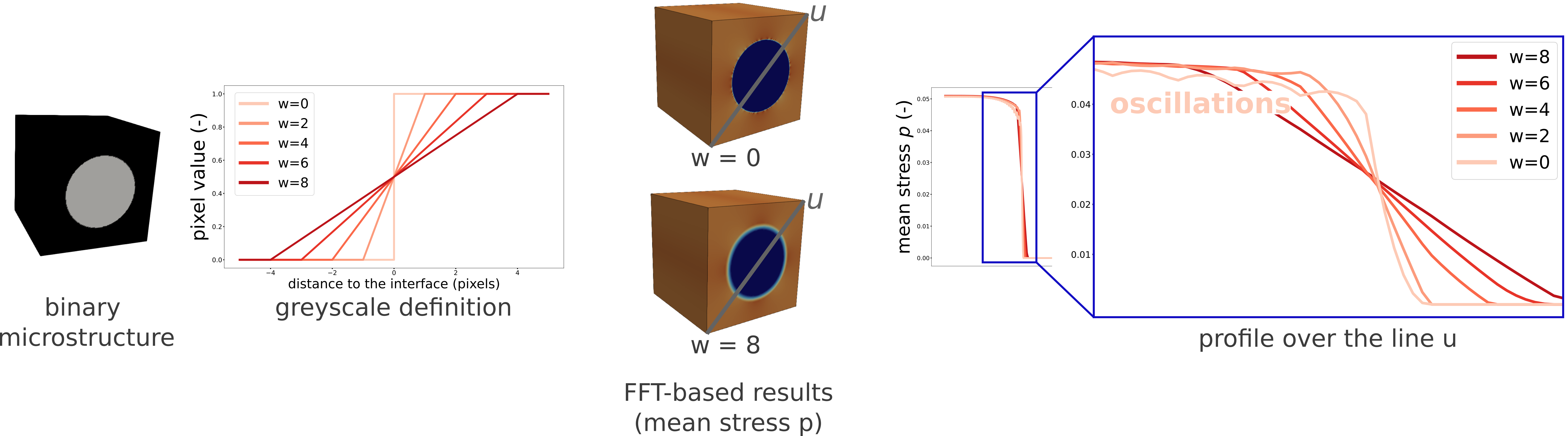}
    \caption{Effect of the interface width $w$ on the existence of artifacts induced by the high contrast.}
    \label{figure interface width}
\end{figure}

To face the artifacts generated by the high contrast in the segmented image, a greyscale approach is proposed in this contribution.
In particular, the discontinuities that exist in the composite media are smoothed over a diffuse interface.
As depicted in Figure \ref{figure interface width}, the width of this interface influences the existence of these high-frequency orders in the Fourier solution. 
The use of 4 voxels for this size appears as a compromise between the reduction of the artifacts and the preservation of a sharp interface.

\newpage

\section{Derivations to compare the thermal and the mechanical mechanisms}
\label{Section derivation TM mechanisms}

The idea of this Section is to develop the governing equations involved during the thermal diffusion test, described in Section \ref{Section Diffusion}, and the mechanical oedometric test, described in Section \ref{Section Young}.
These derivations will help to understand the correlation between the thermal-based physical tortuosity and the Young-based physical tortuosity, see Figure \ref{Figure tau phys tau phys}a.
In the following, a domain $\Omega$, composed of pore and solid phases, is investigated.

\subsection{The thermal mechanisms}

Considering a steady state, the governing equation for the thermal flow equilibrium is shown in Equation \ref{Eq Equi T 0}.
Then, the Fourier's law described in Equation \ref{Eq Fourier} is integrated, and the following derivations are specified.

\begin{align}
    \nabla \cdot \boldsymbol{q^\theta} &= 0 \label{Eq Equi T 0}\\
    \nabla \cdot \left(-\lambda\cdot\boldsymbol{\nabla}\theta\right) &= 0 \\
    \frac{\partial\lambda}{\partial x}\frac{\partial\theta}{\partial x} + \lambda\frac{\partial^2\theta}{\partial x^2} + \frac{\partial\lambda}{\partial y}\frac{\partial\theta}{\partial y} + \lambda\frac{\partial^2\theta}{\partial y^2} + \frac{\partial\lambda}{\partial z}\frac{\partial\theta}{\partial z} + \lambda\frac{\partial^2\theta}{\partial z^2}  &= 0 \label{Eq Equi T}
\end{align}

\subsection{The mechanical mechanisms}

Considering a steady state, the governing equation for the mechanical equilibrium is presented in Equation \ref{Eq Equi M 0}.
Then, the thermoporoelastic law described in Equation \ref{Eq Poromechanics} is integrated, assuming $u=0$ and $\theta=0$.
Subsequently, the following derivations are specified.

\begin{align}
    \boldsymbol{\nabla} \cdot \boldsymbol{\sigma} = \boldsymbol{0} \label{Eq Equi M 0}\\
    \begin{cases}
    \frac{\partial \sigma_{xx}}{\partial x} + \frac{\partial \sigma_{xy}}{\partial y} + \frac{\partial \sigma_{xz}}{\partial z} &=0 \\
    \frac{\partial \sigma_{yx}}{\partial x} + \frac{\partial \sigma_{yy}}{\partial y} + \frac{\partial \sigma_{yz}}{\partial z} & =0 \\
    \frac{\partial \sigma_{zx}}{\partial x} + \frac{\partial \sigma_{zy}}{\partial y} + \frac{\partial \sigma_{zz}}{\partial z} & =0
    \end{cases}\\
    \begin{cases}
    \frac{\partial \,\left((2\mu+l)\,\epsilon_{xx}+l\,\epsilon_{yy}+l\,\epsilon_{zz}\right)}{\partial x} + \frac{\partial\, 2\mu\,\epsilon_{xy}}{\partial y} + \frac{\partial\, 2\mu\,\epsilon_{xz}}{\partial z} &=0 \\
    \frac{\partial \, 2\mu\,\epsilon_{xy}}{\partial x} + \frac{\partial \,\left(l\,\epsilon_{xx}+(2\mu+l)\,\epsilon_{yy}+l\,\epsilon_{zz}\right)}{\partial y} + \frac{\partial \, 2\mu\,\epsilon_{yz}}{\partial z} & =0 \\
    \frac{\partial \, 2\mu\,\epsilon_{xz}}{\partial x} + \frac{\partial \, 2\mu\,\epsilon_{yz}}{\partial y} + \frac{\partial \left(l\,\epsilon_{xx}+l\,\epsilon_{yy}+(2\mu+l)\,\epsilon_{zz}\right)}{\partial z} & =0
    \end{cases}\\
    \text{With $\mu$ and $l$ the Lamé constants}\nonumber\\
    \begin{cases}
    \frac{\partial \,(2\mu+l)}{\partial x}\epsilon_{xx} + (2\mu+l)\frac{\partial\epsilon_{xx}}{\partial x} + 
    \frac{\partial l}{\partial x}\epsilon_{yy} + l\frac{\partial \epsilon_{yy}}{\partial x} + 
    \frac{\partial l}{\partial x}\epsilon_{zz} + l\frac{\partial\epsilon_{zz}}{\partial x} + &\\
    \frac{\partial\, 2\mu}{\partial y}\epsilon_{xy} +  2\mu\frac{\partial\epsilon_{xy}}{\partial y} + 
    \frac{\partial\, 2\mu}{\partial z}\epsilon_{xz} + 2\mu\frac{\partial\epsilon_{xz}}{\partial z} &=0\\
    \frac{\partial l}{\partial y}\epsilon_{xx} + l\frac{\partial \epsilon_{xx}}{\partial y} + 
    \frac{\partial \,(2\mu+l)}{\partial y}\epsilon_{yy} + (2\mu+l)\frac{\partial\epsilon_{yy}}{\partial y} + 
    \frac{\partial l}{\partial y}\epsilon_{zz} + l\frac{\partial\epsilon_{zz}}{\partial y} + &\\
    \frac{\partial\, 2\mu}{\partial x}\epsilon_{xy} +  2\mu\frac{\partial\epsilon_{xy}}{\partial x} + 
    \frac{\partial\, 2\mu}{\partial z}\epsilon_{yz} + 2\mu\frac{\partial\epsilon_{yz}}{\partial z} &=0\\
    \frac{\partial l}{\partial z}\epsilon_{xx} + l\frac{\partial \epsilon_{xx}}{\partial z} + 
    \frac{\partial l}{\partial z}\epsilon_{yy} + l\frac{\partial\epsilon_{yy}}{\partial z} + 
    \frac{\partial \,(2\mu+l)}{\partial z}\epsilon_{zz} + (2\mu+l)\frac{\partial\epsilon_{zz}}{\partial z} + &\\
    \frac{\partial\, 2\mu}{\partial x}\epsilon_{xz} +  2\mu\frac{\partial\epsilon_{xz}}{\partial x} + 
    \frac{\partial\, 2\mu}{\partial y}\epsilon_{yz} + 2\mu\frac{\partial\epsilon_{yz}}{\partial y} &=0
    \end{cases}\\
    \text{Applying $\epsilon_{ij}=\frac{\partial v_i}{\partial e_j}=v_{i,\,j}$, with $v_i$ the displacement in the direction $i$}\nonumber\\
    \begin{cases}
    \frac{\partial \,(2\mu+l)}{\partial x}v_{x,\,x} + (2\mu+l)\,v_{x,\,xx} + 
    \frac{\partial l}{\partial x}v_{y,\,y} + l \,v_{y,\,yx} + 
    \frac{\partial l}{\partial x}v_{z,\,z} + l\,v_{z,\,zx} + &\\
    \frac{\partial\, 2\mu}{\partial y}v_{x,\,y} +  2\mu\,v_{x,\,yy} + 
    \frac{\partial\, 2\mu}{\partial z}v_{x,\,z} + 2\mu\,v_{x,\,zz} &=0\\
    \frac{\partial l}{\partial y}v_{x,\,x} + l\,v_{x,\,xy} + 
    \frac{\partial \,(2\mu+l)}{\partial y}v_{y,\,y} + (2\mu+l)\,v_{y,\,yy} + 
    \frac{\partial l}{\partial y}v_{z,\,z} + l\,v_{z,\,zy} + &\\
    \frac{\partial\, 2\mu}{\partial x}v_{x,\,y} +  2\mu\,v_{x,\,yx} + 
    \frac{\partial\, 2\mu}{\partial z}v_{y,\,z} + 2\mu\,v_{y,\,zz} &=0\\
    \frac{\partial l}{\partial z}v_{x,\,x} + l\,v_{x,\,xz} + 
    \frac{\partial l}{\partial z}v_{y,\,y} + l\,v_{y,\,yz} + 
    \frac{\partial \,(2\mu+l)}{\partial z}v_{z,\,z} + (2\mu+l)\,v_{z,\,zz} + &\\
    \frac{\partial\, 2\mu}{\partial x}v_{x,\,z} +  2\mu\,v_{x,\,zx} + 
    \frac{\partial\, 2\mu}{\partial y}v_{y,\,z} + 2\mu\,v_{y,\,zy} &=0
    \end{cases}\\
    \text{Applying $v_{i,\,jk}=v_{i,\,kj}$}\nonumber\\
    \text{and $v_{i,\,kj}=\frac{\partial \epsilon_{ik}}{\partial e_j}=\frac{\partial \epsilon_{ki}}{\partial e_j}=v_{k,\,ij}$}\nonumber\\
    \begin{cases}
    \frac{\partial \,(2\mu+l)}{\partial x}v_{x,\,x} + (2\mu+l)\,v_{x,\,xx} +&\\
    \frac{\partial\, 2\mu}{\partial y}v_{x,\,y} + (2\mu+l) \,v_{x,\,yy} +   
    \frac{\partial\, 2\mu}{\partial z}v_{x,\,z} + (2\mu+l)\,v_{x,\,zz} + &\\
    \frac{\partial l}{\partial x}v_{y,\,y} + 
    \frac{\partial l}{\partial x}v_{z,\,z}   &=0\\
    \frac{\partial \,(2\mu+l)}{\partial y}v_{y,\,y} + (2\mu+l)\,v_{y,\,yy} + &\\
    \frac{\partial\, 2\mu}{\partial x}v_{y,\,x} + (2\mu +l)\,v_{y,\,xx} + 
    \frac{\partial\, 2\mu}{\partial z}v_{y,\,z} + (2\mu+l)\,v_{y,\,zz} + &\\
    \frac{\partial l}{\partial y}v_{x,\,x} + 
    \frac{\partial l}{\partial y}v_{z,\,z}&=0\\
    \frac{\partial \,(2\mu+l)}{\partial z}v_{z,\,z} + 
    (2\mu+l)\,v_{z,\,zz} + &\\
    \frac{\partial\, 2\mu}{\partial x}v_{z,\,x} + (2\mu+l)\,v_{z,\,xx} + 
    \frac{\partial\, 2\mu}{\partial y}v_{z,\,y} + (2\mu+l)\,v_{z,\,yy} + &\\
    \frac{\partial l}{\partial z}v_{x,\,x} + \frac{\partial l}{\partial z}v_{y,\,y} &=0
    \end{cases} \label{Eq Equi M}
\end{align}

\subsection{Comparison between the mechanisms}
\label{Subsection Comparison Mechanisms}

Once the governing equations are developed, see Equations \ref{Eq Equi T} and \ref{Eq Equi M}, the first-order approximation is to consider $\lambda$, $\mu$, and $l$ constant in $\Omega$.
Then, Equations \ref{Eq Equi T} and \ref{Eq Equi M} appear similar, following the form $C\frac{\partial^2X}{\partial x ^2}+C\frac{\partial^2X}{\partial y ^2}+C\frac{\partial^2X}{\partial z ^2}=0$, with $C=\lambda$ or $=2\mu+l$ and $X=\theta$, $=v_x$, $=v_y$, or $=v_z$.

However, this first-order approximation does not verify the spatial variation of the parameters $\lambda$, $\mu$, and $l$ in the porous samples $\Omega$ investigated herein.
Integrating this fluctuation, Equations \ref{Eq Equi T} and \ref{Eq Equi M} seem similar, but they remain distinct.
From these derivations, it appears that the mechanisms differ with the tortuous aspect of the solid phase.
A further investigation on this point is conducted in the Section \ref{Section T M mechanisms}.

\section{Algorithms to characterize physical fields}
\label{Section Algorithms}

Section \ref{Section T M mechanisms} focuses on the similarities between the mechanisms involved in the thermal diffusion test and the mechanical oedometric test.
In particular, physical fields are compared in order to emphasize the differences.
To do so, different algorithms are applied to process the data obtained.

The first idea is to compare the orientation of the principal directions of the stress and strain tensors with the direction of the thermal flux.
The process is described in Algorithm \ref{Algo Directions Tensor Flux} and the result is depicted in Figure \ref{Figure tau solid dot ther mec}.

\begin{algorithm}[h]
\caption{Determine the orientation of the principal directions of a tensor $\boldsymbol{\tau}$ compared to the direction of the thermal flux $\boldsymbol{q^\theta}$.}
\label{Algo Directions Tensor Flux}
\begin{algorithmic}
\ForAll {points in the solid phase domain}
    \State compute the eigenvalues and eigenvectors $v^{\boldsymbol{\tau}}$ of $\boldsymbol{\tau}$ \Comment{$\boldsymbol{\tau}=\boldsymbol{\epsilon}$ or $\boldsymbol{\sigma}$}
    \State read the unit vector of the thermal flux $u^{ther}$
    \ForAll {the eigenvalues in descending order}
        \State compute $|u^{ther}\cdot v^{\boldsymbol{\tau}}|$ \Comment{saved to compute a mean}
    \EndFor
\EndFor
\State compute the mean values $|u^{ther}\cdot v^{\boldsymbol{\tau}}|$ \Comment{for the three eigenvalues}
\end{algorithmic}
\end{algorithm} 

Then, a focus is made on the orientation of the principal directions of the stress and strain tensors compared to the directrix of the spiral-based microstructures.
The process is described in Algorithm \ref{Algo Directions Tensor} and the result is depicted in Figure \ref{Figure dot uv}.

\begin{algorithm}[h]
\caption{Determine the orientation of the principal directions of a tensor $\boldsymbol{\tau}$ compared to the directrix of the spiral investigated.}
\label{Algo Directions Tensor}
\begin{algorithmic}
\ForAll {points $P$ in the domain $\Omega$}
    \State compute the distance $d_P$ of $P$ to the directrix of the spiral  
    \State compute the tangential vector $u^{spiral}$ of the directrix at the projected point of $P$
    \If {$P$ in the solid phase $\Omega_s$ \textbf{and} $d_P$ smaller than one voxel size}
        \State compute the eigenvalues and eigenvectors $v^{\boldsymbol{\tau}}$ of $\boldsymbol{\tau}$ \Comment{$\boldsymbol{\tau}=\boldsymbol{\epsilon}$ or $\boldsymbol{\sigma}$}
        \ForAll {the eigenvalues in descending order}
            \State compute $|u^{spiral}\cdot v^{\boldsymbol{\tau}}|$ \Comment{saved to compute a mean}
        \EndFor
    \EndIf
\EndFor
\State compute the mean values $|u^{spiral}\cdot v^{\boldsymbol{\tau}}|$ \Comment{for the three eigenvalues}
\end{algorithmic}
\end{algorithm}

Finally, the nature of the mechanical energy in the microstructure is determined with the Algorithm \ref{Algo Energies Nature} and the result is depicted in Figure \ref{Figure f Evol Etot}.

\begin{algorithm}[h]
\caption{Determine the distribution of the natures of the mechanical energy $\mathcal{E}^{mec}$.}
\label{Algo Energies Nature}
\begin{algorithmic}
\ForAll {points $P$ in the domain $\Omega$}
    \State compute the distance $d_P$ of $P$ to the directrix of the spiral  
    \If {$P$ in the solid phase $\Omega_s$ \textbf{and} $d_P$ smaller than one voxel size}
        \State compute and save the energies $\mathcal{E}^{pp}$, $\mathcal{E}^{pd}$, $\mathcal{E}^{dp}$, and $\mathcal{E}^{dd}$ \Comment{see Equation \ref{Eq Energies Nature}}
    \EndIf
\EndFor
\State compute the mean values of $\mathcal{E}^{pp}$, $\mathcal{E}^{pd}$, $\mathcal{E}^{dp}$, and $\mathcal{E}^{dd}$ 
\State compute the ratios $\mathcal{E}^{pp}/\mathcal{E}^{mec}$, $\mathcal{E}^{pd}/\mathcal{E}^{mec}$, $\mathcal{E}^{dp}/\mathcal{E}^{mec}$, and $\mathcal{E}^{dd}/\mathcal{E}^{mec}$ 
\end{algorithmic}
\end{algorithm}


\newpage

\bibliography{bibliography}
\bibliographystyle{ieeetr}

\end{document}